\documentclass{article}

\usepackage{amsfonts,amsmath,amssymb}
\usepackage{mathtools}
\usepackage{graphicx}
\usepackage{color}
\usepackage{subcaption}
\usepackage{placeins}
\usepackage{hyperref}
\usepackage{tikz}
\usepackage{multirow}
\usepackage{lineno}

\usepackage[backend=biber, style=numeric, sorting=none, giveninits=true]{biblatex}
\title{Solving the Poisson-Boltzmann Equation with Volume-Surface Integral Equations}
\author{
Mauricio Guerrero-Montero\thanks{Department of Mechanical Engineering, Universidad Técnica Federico Santa María, Valparaíso, Chile}
\and
Ignacio Labarca-Figueroa\thanks{Institute for Mathematical and Computational Engineering, School of Engineering and Faculty of Mathematics, Pontificia Universidad Católica de Chile, Santiago, Chile}
\and
Alberto Almuna-Morales\thanks{Department of Mechanical Engineering, University College London, London, United Kingdom}
\and
Danilo Aballay\footnotemark[2]
\and
Christopher D. Cooper\footnotemark[1] \thanks{Contact: christopher.cooper@usm.cl}
\and
Elwin van 't Wout\footnotemark[2] \thanks{Contact: e.wout@uc.cl}
}
\date{\today}

\begin{document}

\maketitle

\begin{abstract}
The linearized Poisson–Boltzmann equation (LPBE) is widely used in molecular electrostatics to compute electrostatic mean-field potentials, free energies and forces. In this work, we present two formulations for solving the LPBE: the volume-surface integral equation (VSIE) method and its coupling with the boundary element method (VSIE–BEM). The VSIE formulation uses volume integrals to account for heterogeneous physical properties, while surface integrals provide an efficient representation of an infinite domain and parameter jumps across interfaces. In the coupled VSIE–BEM formulation, a boundary integral representation for the interior region provides additional memory savings. The proposed formulations are verified by comparing the computed solvation energies with results from other numerical methods and with analytical solutions for a spherical geometry. Their applicability is then assessed using larger, more realistic biomolecular systems, including calculations that account for a spatially linear variation in permittivity. The VSIE–BEM coupling achieves greater computational efficiency than VSIE on fine meshes, particularly in memory consumption. These results highlight its potential to address large-scale molecular electrostatics problems and motivate further research to improve its computational performance.

\end{abstract}

%\linenumbers

\section{Introduction}

Electrostatic interactions are fundamental to a wide range of biological processes, governing molecular stability, solvation, and intermolecular recognition. To describe these interactions, continuum electrostatic models have become an efficient alternative to explicit solvent simulations by representing the solvent as a dielectric medium rather than modeling individual solvent molecules. Among these models, the linearized Poisson–Boltzmann equation (LPBE) \cite{fogolari1999biomolecular} has become a widely adopted framework for computing mean-field electrostatic potentials, solvation free energies, and molecular interaction energies in biomolecular systems \cite{shen1995calculation, Baker2004, roux1999implicit, decherchi2015implicit}.

The LPBE is derived from Gauss's law by incorporating the screening effects of mobile ions within a continuum electrolyte. In this framework, a biomolecule is represented as a low-dielectric, ion-excluded solute region, containing fixed atomic point charges, while the surrounding solvent is modeled as an infinite high-dielectric ionic medium. When mean-field descriptions are appropriate, this implicit solvent representation provides an effective balance between physical accuracy and computational efficiency, making the LPBE one of the standard models for biomolecular electrostatic calculations.

Several numerical approaches have been developed for the solution of the LPBE, including finite difference methods (FDM) \cite{GilsonETal1985,BakerETal2001,rocchia2001extending,boschitsch2011fast,chen2011mibpb,JurrusETal2018}, finite element methods (FEM) \cite{cortis1997numerical,chen2007finite,xie2007new,bond2010first,di2025nextgenpb}, boundary element methods (BEM) \cite{shaw1985theory,yoon1990boundary,juffer1991electric,boschitsch2002fast,LuETal2006,geng2013treecode,cooper2014biomolecular,search2022towards,altman2009accurate}, (semi-)analytical methods \cite{felberg2017pb,siryk2022arbitrary,jha2023linear,jha2023domain}, and hybrid formulations \cite{boschitsch2004hybrid,ying2018hybrid,bsbbbc2023coupling,guerrero2026self}. The most popular implementations, APBS \cite{BakerETal2001} and Delphi \cite{gilson1988calculation,rocchia2001extending,li2019delphi}, use FDM. However, FEM and BEM codes offer competitive alternatives, especially as they naturally consider point-charges and dielectric-interfaces more accurately. 

Most conventional approaches adopt a two-region description of the molecular system, where the solute and solvent domains are separated by a dielectric interface. However, the mean-field description is known to struggle at interfaces, where the effective dielectric constant is far from being a constant value of bulk solvent ($\epsilon=80$) \cite{fumagalli2018anomalously,bonthuis2011dielectric}. This motivated the development of modified treatments near the molecular surface, such as smoothed permittivity variations \cite{xue2017unified,wang2021regularization}. 

While volumetric solvers can readily handle spatially varying parameters, standard BEM formulations are restricted to piecewise-constant material properties within each subdomain. Coupled FEM-BEM approaches allow for locally heterogeneous parameters, but their system matrices become ill-conditioned for large problem sizes \cite{guerrero2025some, wout2022fembem}. In this manuscript, we propose using volume-surface integral equation (VSIE) formulations for solving the LPBE on biomolecular models with dielectric layers at the solute-solvent interface. To the best of the authors' knowledge, this is the first application of VSIE to solve the LPBE. A similar volume-integral approach to solve the LPBE through a Lippmann-Schwinger equation, that does not have a surface integral, was proposed by Wang {\it et al.} \cite{wang2021fast}. They apply this strategy to model membrane proteins, such as ion channels, by considering the membrane as a dielectric slab; however, results are limited to simplified molecular geometries. 

The VSIE formulation has been successfully applied to a wide range of acoustic \cite{bleszynski2008fast, costabel2012essential, groth2021accelerating, LH24, L24, almuna2026full} and electromagnetic problems \cite{schaubert1984tetrahedral, lu2000coupled, van2008well, LH25}. The primary strengths of VSIE formulations are accentuated when the computational model includes an unbounded domain, locally heterogeneous material properties, sharp material contrasts, or point sources. In the context of molecular electrostatics, VSIE formulations naturally accommodate spatially varying dielectric distributions in the intermediate layer between the solute and solvent. Their application is particularly attractive when these heterogeneous regions occupy a relatively small volume compared to the dielectric surfaces, thereby keeping dense matrix representations computationally affordable. As a final remark, in case only the inverse Debye-Hückel length is spatially variant and the relative permittivity is globally constant, the VSIE reduces to the Lippmann-Schwinger equation, which is a simpler framework that is often used in optics~\cite{hage1991scattering, draine1994discrete, yurkin2007discrete}. However, such simplification may be too restrictive for biomolecular electrostatics, and we will use the more elaborate VSIE formulation.

In this work, we propose two VSIE frameworks. First, we will derive an integral formulation that combines volume integrals in the intermediate and solute domains with surface integrals at their dielectric interfaces. This formulation naturally allows for unbounded solvent domains, parameter jumps across dielectric interfaces, heterogeneous subdomains, and point charges. Second, we will derive a coupled volume-surface integral equation--boundary element method (VSIE-BEM) formulation for the LPBE that combines the complementary strengths of both approaches. The VSIE formulation is employed only in localized regions where the heterogeneous physical parameters must be represented volumetrically, while the remaining computational domain is treated using the BEM formulation. This strategy preserves the computational efficiency of boundary integral methods while extending their applicability to problems involving heterogeneous media.

\newcommand{\cte}{\frac{e_c}{\epsilon_0 k_BT}}
\newcommand{\ccte}{\frac{k_BT}{e_c}} 
\newcommand{\KS}{\mathcal{K}}
\newcommand{\VS}{\mathcal{V}}
\newcommand{\Mw}{M}
\newcommand{\Kw}{K}
\newcommand{\Vw}{V}
\newcommand{\Tw}{T}
\newcommand{\fw}{f}
\newcommand{\MwB}{\tilde{M}}
\newcommand{\KwB}{\tilde{K}}
\newcommand{\VwB}{\tilde{V}}

\section{Methodology}

This section introduces the model equations and derives the novel VSIE formulations to solve biomolecular electrostatics.

\subsection{Model problem}

The LPBE is given by
\begin{equation} 
    \label{eq:EcGeneral_LPBE}
    -\mathrm{div}\left(\epsilon(\mathbf{x})\nabla\phi(\mathbf{x})\right) + \bar{\kappa}^{2}(\mathbf{x})\phi(\mathbf{x}) = \cte\rho(\mathbf{x}),
\end{equation}
where $\epsilon(\mathbf{x})$ is the relative permittivity $[-]$, $\rho(\mathbf{x})$ is the charge density $[C/\text{\AA}^{3}]$, $\bar{\kappa}(\mathbf{x})=\sqrt{\epsilon(\mathbf{x})}\kappa(\mathbf{x})$ where $\kappa(\mathbf{x})$ is the inverse Debye–Hückel length $[1/\text{\AA}]$, $\phi(\mathbf{x})$ is the nondimensional electrostatic potential $[-]$, $k_{B}$ is the Boltzmann constant $[J/K]$, $T$ is the absolute temperature $[K]$, $e_c$ is the elementary charge $[C]$, $\epsilon_{0}$ is the vacuum permittivity $[F/m]$, and $\mathbf{x}$ denotes the position [\AA]. To convert from the nondimensional value $\phi(\mathbf{x})$ to the SI unit $[V]$, one can multiply by the constant $k_{B}T/e_c$.

\subsubsection{Single-domain model}

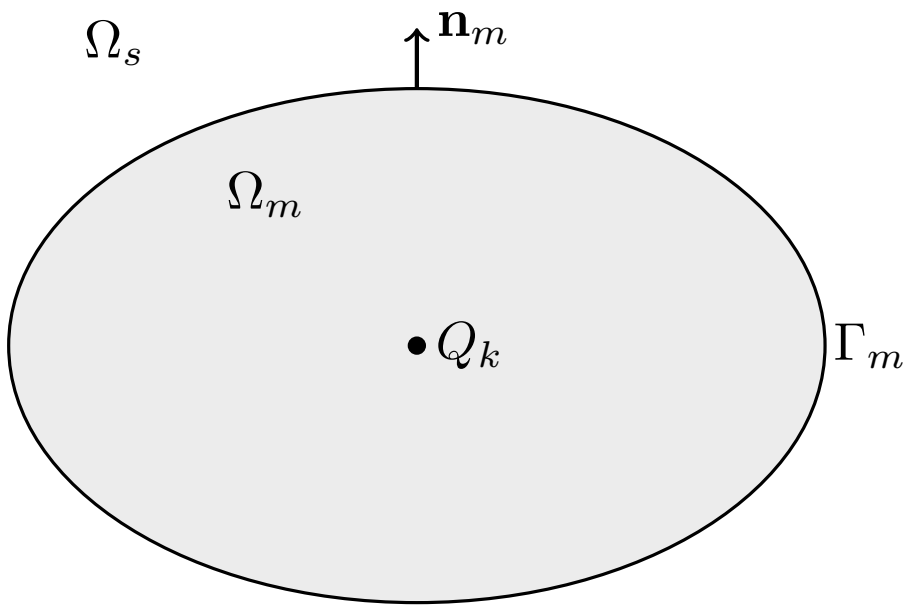
\begin{figure}[htbp]
	\centering
	\begin{tikzpicture}
		\node at (-2,2) {$\Omega_{s}$};
        \draw[semithick, fill=gray!15] (0,0) ellipse (2.7 and 1.7); 
        \node at (-1,1){$\Omega_m$};
        \node at (0.35,0){$Q_k$};
        \draw[semithick, fill=black] (0,0) ellipse (0.05 and 0.05); 
		\node at (3,0) {$\Gamma_m$};
        \draw[thick, ->](0,1.7)--(0,2.1) node[right] {$\mathbf{n}_m$};
	\end{tikzpicture}
    \caption{Representation of the single-domain model with a single dielectric interface.}
    \label{fig:1_Interfaz}
\end{figure}

One of the most common applications of the LPBE to molecular solvation problems considers a geometry with two volumetric regions and an interface, as illustrated in Figure \ref{fig:1_Interfaz}. In this case, the three-dimensional solute domain $\Omega_m$ and the solvent domain $\Omega_s$ are separated by a dielectric interface $\Gamma_m$. The volumetric regions are open domains, meaning that they exclude the dielectric interface. Furthermore, $\mathbf{n}_m$ denotes a unit normal vector at $\Gamma_m$ that points outwards of the subdomain $\Omega_m$ towards the exterior domain $\Omega_s$.

In the single-domain model, the relative permittivity and the inverse Debye-Hückel length are assumed to be piecewise constant in the subdomains. That is,
\begin{equation}
    \begin{aligned}
        \label{eq:Variables_1_Interfaz}
        \epsilon(\mathbf{x}) &= 
        \begin{cases} 
             \epsilon_{m}, & \mathbf{x}\in\Omega_{m}; \\ 
             \epsilon_{s}, & \mathbf{x}\in \Omega_s;
        \end{cases} \\
        \bar{\kappa}^{2}(\mathbf{x}) &= 
        \begin{cases} 
             \epsilon_{m}\kappa_{m}^{2}, & \mathbf{x}\in\Omega_{m}; \\  
             \epsilon_{s}\kappa_{s}^{2}, & \mathbf{x}\in\Omega_s.
        \end{cases}
    \end{aligned}
\end{equation}
Furthermore, the charge density will be modeled as
\begin{equation}
    \rho(\mathbf{x}) = \begin{cases} 
        \rho_m(\mathbf{x}), & \mathbf{x}\in\Omega_{m}; \\ 
        0, & \mathbf{x}\in \Omega_s,
    \end{cases}
\end{equation}
where
\begin{equation}
    \rho_{m}(\mathbf{x}) = \sum_{k=1}^{N} Q_{k} \delta\left (\mathbf{x}-\mathbf{x}_{k}\right)
\end{equation}
is a distribution of $N$ point charges ($Q_k$), expressed in units of the elementary charge. They are all located in the solute domain, at positions $\mathbf{x}_k \in \Omega_m$. The nondimensional electrostatic potential $\phi$ is defined as
\begin{equation}
    \label{eq:Phi_1_Interfaz}
    \phi(\mathbf{x}) = \begin{cases} 
        \phi_m(\mathbf{x}),  & \mathbf{x} \in \Omega_m; \\
        \phi_s(\mathbf{x}),  & \mathbf{x} \in \Omega_s.
    \end{cases}
\end{equation}
Notice that the above variables are all defined in the open subdomains $\Omega_m$ and $\Omega_s$. For the variables at the interface~$\Gamma_m$, let us first define the Dirichlet traces
\begin{equation}
    \label{eq:dirichlet_trace}
    \psi^{\pm}_\star(\mathbf{x}) = \lim_{\tilde{\mathbf{x}}\in \Omega^{\pm} \to \mathbf{x} \in \Gamma_\star}\phi^{\pm}(\tilde{\mathbf{x}}) \text{ for } \mathbf{x} \in \Gamma_\star
\end{equation}
and their normal derivative, or Neumann traces,
\begin{equation}
    \label{eq:neumann_trace}
    \partial_{\mathbf{n}_\star} \psi^{\pm}_\star(\mathbf{x}) = \lim_{\tilde{\mathbf{x}}\in \Omega^{\pm} \to \mathbf{x} \in \Gamma_\star} \nabla \phi^{\pm}(\tilde{\mathbf{x}})\cdot \mathbf{n}_\star(\mathbf{x}) \text{ for } \mathbf{x} \in \Gamma_\star.
\end{equation}
These traces are defined in general terms to accommodate different geometries. Here, the subscript $\star$ indicates the specific interface, for example, $\Gamma_\star = \Gamma_m$ in Figure~\ref{fig:1_Interfaz}. Furthermore, $\Omega^+$ and $\Omega^-$ are the domains exterior and interior to the interface $\Gamma_\star$, respectively. The variables $\phi^+(\mathbf{x})$ and $\phi^-(\mathbf{x})$ are the nondimensional electrostatic potential in the regions exterior and interior to the interface $\Gamma_\star$, respectively.

Substituting the piecewise expressions of the variables into Equation~\eqref{eq:EcGeneral_LPBE} yields a system of partial differential equations for the solute and solvent domains. Furthermore, the continuity of the electrostatic potential and the jump in the electric displacement across $\Gamma_m$ provide the interface conditions. Together, we obtain
\begin{equation}
    \label{eq:Ec_General_1_Interfaz}
    \begin{cases}
        -\epsilon_{m}\nabla^{2} \phi_{m}(\mathbf{x})+\epsilon_{m} \kappa_{m}^{2}\phi_{m}(\mathbf{x})= \cte\rho_{m}(\mathbf{x}), & \mathbf{x} \in \Omega_{m}; \\[2mm]
        -\epsilon_{s} \nabla^{2}\phi_{s}(\mathbf{x})+\epsilon_{s} \kappa_{s}^{2}\phi_{s}(\mathbf{x})=0, & \mathbf{x} \in \Omega_{s}; \\[2mm]
        \psi_{m}^{-}(\mathbf{x})=\psi_{m}^{+}(\mathbf{x}), & \mathbf{x} \in \Gamma_{m}; \\[2mm]
        \epsilon_m\partial_{\mathbf{n}_m}\psi_{m}^{-}(\mathbf{x})=\epsilon_s\partial_{\mathbf{n}_m}\psi_{m}^{+}(\mathbf{x}), & \mathbf{x} \in \Gamma_{m};
    \end{cases}
\end{equation}
the LPBE for the single-domain model.

\subsubsection{Layered model}

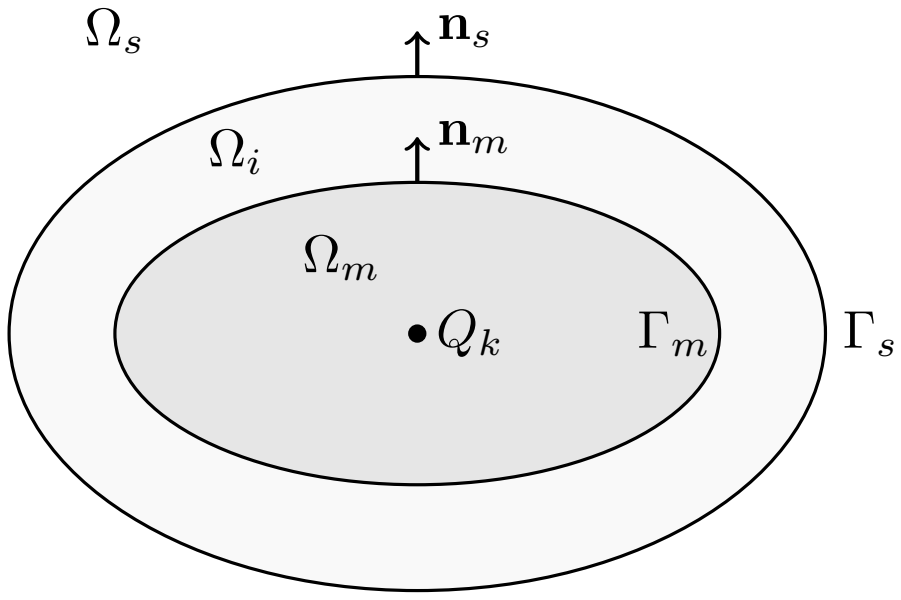
\begin{figure}[htbp]
	\centering
	\begin{tikzpicture}
		\node at (-2,2) {$\Omega_s$};
        \draw[semithick, fill=gray!5] (0,0) ellipse (2.7 and 1.7); 
        \draw[semithick, fill=gray!20] (0,0) ellipse (2 and 1); 
        \node at (-0.5,0.5) {$\Omega_m$};
		\node at (1.7,0) {$\Gamma_m$};
        \draw[thick, ->](0,1)--(0,1.3) node[right] {$\mathbf{n}_m$};
        \node at (-1.2,1.2){$\Omega_i$};
		\node at (3,0) {$\Gamma_s$};
        \draw[thick, ->](0,1.7)--(0,2.0) node[right] {$\mathbf{n}_{s}$};
        \node at (0.35,0){$Q_k$};
        \draw[semithick, fill=black](0,0) ellipse (0.05 and 0.05); 
	\end{tikzpicture}
    \caption{Representation of the layered model with two dielectric interfaces.}
    \label{fig:2_Interfaces}
\end{figure}

The single-domain model, depicted in Figure~\ref{fig:1_Interfaz}, models the change between the solvent and solute as a sharp dielectric interface $\Gamma_m$. This means that the relative permittivity~$\epsilon(\mathbf{x})$ is assumed to remain constant in the solute and solvent domains when approaching the dielectric interface. However, this is a simplified description of the physics at the solvent-solute interface. In particular, it neglects the effects of the first hydration layers, whose interactions with the solute atoms restrict their mobility in response to an external electric field \cite{pal2004anomalous,sterpone2012magnitude,li2013dielectric}. Moreover, the dielectric permittivity of confined solvents is known to be significantly lower than its bulk value~\cite{fumagalli2018anomalously}. To account for these effects, we extend the conventional single-interface model to a two-interface model, as illustrated in Figure \ref{fig:2_Interfaces}. This model introduces an additional intermediate domain, denoted by $\Omega_i$, an open domain located between the solute and solvent regions. It has two dielectric interfaces, denoted by $\Gamma_m$ and $\Gamma_s$.

In this layered model, the physical variables are defined piecewise in the three volumetric subdomains as
\begin{equation}
    \begin{aligned}
        \label{eq:Variables_2_Interfaces}
        \epsilon(\mathbf{x}) &= 
        \begin{cases} 
             \epsilon_{m}, & \mathbf{x}\in\Omega_{m}; \\ 
             \epsilon_{i}(\mathbf{x}), & \mathbf{x}\in\Omega_{i}; \\ 
             \epsilon_{s}, & \mathbf{x}\in \Omega_{s};
        \end{cases} \\
        \bar{\kappa}^{2}(\mathbf{x}) &= 
        \begin{cases} 
             \epsilon_{m}\kappa_{m}^{2}, & \mathbf{x}\in\Omega_{m};  \\ 
             \epsilon_{i}(\mathbf{x})\kappa_{i}^{2}(\mathbf{x}), & \mathbf{x}\in\Omega_{i};  \\  
             \epsilon_{s}\kappa_{s}^{2}, & \mathbf{x}\in\Omega_{s};
        \end{cases}
    \end{aligned}
\end{equation}
where the relative permittivity and the inverse Debye-Hückel length are constant in the solvent and solute subdomains but may be heterogeneous in the intermediate subdomain. See Appendix~\ref{appendix:heterogeneous} for an example of a heterogeneous intermediate model, where the permittivity varies linearly. Since the point charges remain in the solute domain, we have
\begin{equation}
    \rho(\mathbf{x}) = \begin{cases} 
        \rho_m(\mathbf{x}), & \mathbf{x}\in\Omega_{m}; \\ 
        0, & \mathbf{x}\in \Omega_{i}; \\
        0, & \mathbf{x}\in \Omega_{s}.
    \end{cases}
\end{equation}
The nondimensional electrostatic potential is written as
\begin{equation}    
    \begin{aligned}
        \label{eq:Phi_2_Interfaces}
        \phi(\mathbf{x}) = \begin{cases}
        \phi_m(\mathbf{x}),  & \mathbf{x} \in \Omega_m; \\
        \phi_i(\mathbf{x}),  & \mathbf{x} \in \Omega_i;  \\
        \phi_s(\mathbf{x}),  & \mathbf{x} \in \Omega_s. \\
        \end{cases}
    \end{aligned}
\end{equation}
Substituting these piecewise descriptions of the variables into Equation~\eqref{eq:EcGeneral_LPBE} yields a system of partial differential equations. Together with the interface conditions, we obtain
\begin{equation} 
    \label{eq:Ec_General_2_Interfaces}
    \begin{cases}
        -\epsilon_{m}\nabla^{2} \phi_{m}(\mathbf{x})+\epsilon_{m} \kappa_{m}^{2}\phi_{m}(\mathbf{x})= \cte\rho_{m}(\mathbf{x}), & \mathbf{x} \in \Omega_{m}; \\[2mm]
        -\nabla(\epsilon_{i}(\mathbf{x})\nabla\phi_{i}(\mathbf{x}))+\epsilon_{i}(\mathbf{x})\kappa_{i}^{2}(\mathbf{x})\phi_{i}(\mathbf{x})=0, & \mathbf{x} \in \Omega_{i}; \\[2mm]
        -\epsilon_{s} \nabla^{2}\phi_{s}(\mathbf{x})+\epsilon_{s} \kappa_{s}^{2}\phi_{s}(\mathbf{x})=0, & \mathbf{x} \in \Omega_{s}; \\[2mm]
        \psi_{m}^{-}(\mathbf{x})=\psi_{m}^{+}(\mathbf{x}), & \mathbf{x} \in \Gamma_{m}; \\[2mm]
        \epsilon_m\partial_{\mathbf{n}_m}\psi_{m}^{-}(\mathbf{x})=\epsilon_i(\mathbf{x})\partial_{\mathbf{n}_m}\psi_{m}^{+}(\mathbf{x}), & \mathbf{x} \in \Gamma_{m}; \\[2mm]
        \psi_{s}^{-}(\mathbf{x})=\psi_{s}^{+}(\mathbf{x}), & \mathbf{x} \in \Gamma_{s}; \\[2mm]
        \epsilon_i(\mathbf{x})\partial_{\mathbf{n}_s}\psi_{s}^{-}(\mathbf{x}) = \epsilon_s\partial_{\mathbf{n}_s}\psi_{s}^{+}(\mathbf{x}), & \mathbf{x} \in \Gamma_{s};
    \end{cases}
\end{equation}
the LPBE system for the layered model.

\subsection{One-Interface VSIE Formulation}

The LPBE system~\eqref{eq:Ec_General_1_Interfaz} for the single-domain model must be solved numerically, as analytical solutions are only available for simple cases like a sphere. In this section, we will design specific VSIE formulations for the LPBE system. The mathematical design follows a similar approach to solving the Helmholtz equation for acoustics (e.g.,~\cite{costabel2015spectrum, LH24, aballay2026nested}). However, we adjusted the formulations for the electrostatic LPBE model, which differs significantly in variable definitions and geometric structure.

\subsubsection{Perturbed Poisson-Boltzmann equation}

The first fundamental step in deriving the VSIE is to consider the effect of the solute domain as a perturbation of the electrostatic potential in the solvent domain. In mathematical terms, the system of partial differential equations will be rewritten as a single partial differential equation for the background domain, with right-hand-side terms that account for the contribution of the bounded subdomain. To achieve this, let us define $\Omega = \Omega_m \cup \Omega_s$, the union of the solute and solvent domains. Notice that $\Omega$ excludes the dielectric interface~$\Gamma_m$. Then, the perturbed model
\begin{multline}
     \label{eq:Ec_Previa1_0I}
     \left(-\nabla_\mathbf{x}^2+\kappa_s^{2}\right)\phi(\mathbf{x}) = \mathrm{div}_\mathbf{x}\left(\left(\frac{\epsilon(\mathbf{x})}{\epsilon_{s}}-1\right)\nabla_\mathbf{x} \phi(\mathbf{x})\right) - \left(\frac{1}{\epsilon_{s}}\bar{\kappa}^{2}(\mathbf{x})-\kappa_{s}^{2}\right)\phi(\mathbf{x}) \\
     + \frac{1}{\epsilon_s}\cte\rho(\mathbf{x}), \quad \mathbf{x}\in\Omega,
\end{multline}
is a single equation for $\phi$ in $\Omega$ that encompasses the two separate partial differential equations for $\Omega_m$ and $\Omega_s$ in the LPBE~\eqref{eq:Ec_General_1_Interfaz}. Here, we use the subscripts $\nabla_\mathbf{x}$ to emphasize that the derivatives are taken with respect to~$\mathbf{x}$. This equation can be simplified by introducing the material contrast variables
\begin{align}
    \label{eq:Constaste_alfa} 
    &\alpha(\mathbf{x}) = \frac{\epsilon(\mathbf{x})}{\epsilon_{s}}-1, & \mathbf{x}\in\Omega; \\
    \label{eq:Constaste_beta} 
    &\beta(\mathbf{x}) = \frac{1}{\epsilon_{s}}\bar{\kappa}^{2}(\mathbf{x})-\kappa_{s}^{2}, &\mathbf{x}\in\Omega;
\end{align}
with support in $\Omega_m$, as they equal zero in the unbounded solvent domain~$\Omega_s$. Therefore, they are compactly supported in $\Omega$. Substituting $\alpha(\mathbf{x})$ and $\beta(\mathbf{x})$ in Equation \eqref{eq:Ec_Previa1_0I} gives
\begin{equation}
     \label{eq:Ec_Previa1_1I}
     \left(-\nabla_\mathbf{x}^2+\kappa_s^{2}\right)\phi(\mathbf{x}) = \mathrm{div}_\mathbf{x}\left(\alpha(\mathbf{x})\nabla_\mathbf{x} \phi(\mathbf{x})\right) - \beta(\mathbf{x})\phi(\mathbf{x}) + \frac{1}{\epsilon_s}\cte\rho(\mathbf{x}), \quad \mathbf{x}\in\Omega,
\end{equation}
the perturbed LPBE.

\subsubsection{Integral equation formulation}

The VSIE design proceeds by writing the perturbed LPBE~\eqref{eq:Ec_Previa1_1I} in an integral equation formulation. For this purpose, we need the Green's function of the modified Helmholtz operator for the solvent. That is, we search for the fundamental solution of
\begin{equation}
    \left(-\nabla_\mathbf{x}^2+\kappa_s^{2}\right)G_{\kappa_s}(\mathbf{x}-\mathbf{y}) = \delta(\mathbf{x}-\mathbf{y}), \quad \mathbf{x},\mathbf{y} \in\mathbb{R}^{3},
\end{equation}
where $\delta$ denotes the Dirac delta distribution. Since this model considers a homogeneous volume, the solution can be found analytically~\cite{duffy2015green}. Precisely,
\begin{equation}
    G_{\kappa_s}(\mathbf{x}-\mathbf{y}) = \frac{e^{-\kappa_s\lvert\mathbf{x}-\mathbf{y}\rvert}}{4\pi\lvert\mathbf{x}-\mathbf{y}\rvert}, \quad \mathbf{x}\neq\mathbf{y}
\end{equation}
is the Green's function of the modified Helmholtz equation.

The next step to obtain an integral representation of the perturbed LPBE is to use the convolution theorem to write the solution as a convolution between the Green's function and the right-hand-side function. Precisely, the convolution theorem~\cite[Lemma~1]{costabel2015spectrum} states that the solution of
\begin{equation} 
    \label{eq:Ec_Helmholtz}
    \left(-\nabla_\mathbf{x}^2+\kappa_s^{2}\right)\phi(\mathbf{x})= \eta(\mathbf{x}),
\end{equation}
for an integrable distribution $\eta(\mathbf{x})$ over $\Omega$ is given by
\begin{equation}
    \label{eq:conv_therorem}
    \phi(\mathbf{x}) = (G_{\kappa_s} \ast \eta)(\mathbf{x}) = \int_{\Omega} G_{\kappa_s}(\mathbf{x}-\mathbf{y})\eta(\mathbf{y})\mathrm{d}\mathbf{y}, \quad \mathbf{x}\in\Omega,
\end{equation}
where $\ast$ denotes the convolution operator. The expression on the right-hand side is also called the Newton potential~\cite{steinbach2008numerical}.

Substituting the right-hand side of the perturbed LPBE~\eqref{eq:Ec_Previa1_1I} for $\eta$ into the convolution representation~\eqref{eq:conv_therorem} yields
\begin{multline}
    \label{eq:Ec_Previa2_1I}
    \phi(\mathbf{x})= \int_{\Omega}G_{\kappa_s}(\mathbf{x}-\mathbf{y})\nabla_\mathbf{y}\cdot\left(\alpha(\mathbf{y})\nabla_\mathbf{y}\phi(\mathbf{y})\right)\mathrm{dy}-\int_{\Omega}G_{\kappa_s}(\mathbf{x}-\mathbf{y})\beta(\mathbf{y})\phi(\mathbf{y})\mathrm{dy}\\ +\frac{1}{\epsilon_s}\cte \int_{\Omega}G_{\kappa_s}(\mathbf{x}-\mathbf{y})\rho(\mathbf{y})\mathrm{dy}, \quad \mathbf{x}\in\Omega.
\end{multline}
Notice that the unknown electrostatic potential~$\phi$ is present inside the volume integrals. Hence, this expression must not be interpreted as an explicit solution but rather as a volume integral equation for the electrostatic potential. This equation could, in theory, be solved using a Galerkin discretization. However, in practice, this is challenging as it requires higher-order discretization to handle the second-order derivatives in the first volume integral. Low-order discretizations are possible after rewriting that integral with calculus identities (see~\cite{costabel2015spectrum, LH24, aballay2026nested}).

Adjusting the acoustics results~\cite[Eq.~(1.7)]{costabel2015spectrum} to the LPBE, the volume integral equation~\eqref{eq:Ec_Previa2_1I} is equivalent to
\begin{multline}
    \label{eq:Ec_Previa3_1I}
    (1+\alpha(\mathbf{x}))\phi(\mathbf{x})  -\int_{\Omega_m}G_{\kappa_s}(\mathbf{x}-\mathbf{y})(\kappa_s^{2}\alpha(\mathbf{y})-\beta(\mathbf{y}))\phi(\mathbf{y})\mathrm{d}\mathbf{y} \\
    + \mathrm{div}_\mathbf{x} \int_{\Omega_m} G_{\kappa_s}(\mathbf{x}-\mathbf{y})(\nabla_\mathbf{y}\alpha(\mathbf{y}))\phi(\mathbf{y})\mathrm{d}\mathbf{y} \\
    + \int_{\Gamma_m} \left(\partial_{\mathbf{n}_m(\mathbf{y})} G_{\kappa_s}(\mathbf{x}-\mathbf{y})\right) \alpha_m(\mathbf{y}) \psi_m^{-}(\mathbf{y}) \mathrm{d}\mathbf{y} \\
    = \frac{1}{\epsilon_s}\cte\int_{\Omega_m}G_{\kappa_s}(\mathbf{x}-\mathbf{y})\rho(\mathbf{y})\mathrm{d}\mathbf{y}, \quad \mathbf{x}\in\Omega.
\end{multline}
Let us highlight three important characteristics of this equation. First, no derivatives of the unknown~$\phi$ are present anymore, allowing for low-order discretization approaches. Second, the integration domains are reduced to the bounded solute domain~$\Omega_m$ as the contrast variables $\alpha$ and $\beta$ and the source $\rho$ are zero in the solvent domain~$\Omega_s$. Third, the equation combines volume integrals over $\Omega_m$ with surface integrals over the dielectric interface~$\Gamma_m$. This surface integral is due to the jump in permittivity at the interface and originates from applying integration by parts to the volume integral (e.g.,~\cite[Lemma~3]{aballay2026nested}). For this reason, Equation~\eqref{eq:Ec_Previa3_1I} is called a VSIE (volume-surface integral equation).

The VSIE~\eqref{eq:Ec_Previa3_1I} cannot be evaluated directly at the interface~$\Gamma_m$. Taking the limit towards the interface, and employing the jump relations of the integral operators (e.g., \cite{steinbach2008numerical, sauter2010boundary}), yields the same expression for $\mathbf{x} \in \Gamma_m$ as Eq.~\eqref{eq:Ec_Previa3_1I} but with the leading term replaced by (see \cite[Lemma~6]{aballay2026nested})
\begin{equation*}
    \left(1 + \frac12\alpha_{\Gamma_m}^-(\mathbf{x}) + \frac12\alpha_{\Gamma_m}^+(\mathbf{x})\right) \phi(\mathbf{x}),
\end{equation*}
where $\alpha_{\Gamma_m}^\pm(\mathbf{x})$ are the exterior and interior traces of $\alpha(\mathbf{x})$ at $\Gamma_m$. See Eq.~\eqref{eq:dirichlet_trace} for the definition of the Dirichlet trace.

\subsubsection{Weak formulation}

We choose to write the VSIE~\eqref{eq:Ec_Previa3_1I} in its weak formulation and subsequently select test and basis functions to obtain a discrete system. Let us introduce the following set of operators:
\begin{equation}
\begin{dcases}
    \label{eq:Terminos_auxiliares}
    \Mw^{\Omega_\Lambda}[\phi_\Lambda] = \int_{\Omega_\Lambda}(1+\alpha_\Lambda(\mathbf{x}))\phi_\Lambda(\mathbf{x})\varphi(\mathbf{x})\mathrm{d}\mathbf{x}; \\   
    \Mw^{\Gamma_\star}[\psi_{\star}] = \int_{\Gamma_\star}\left(1+\frac{1}{2}\alpha_{\Gamma_{\star}}^-(\mathbf{x})+\frac{1}{2}\alpha_{\Gamma_{\star}}^+(\mathbf{x})\right)\psi_{\star}(\mathbf{x})\varphi(\mathbf{x})\mathrm{d}\mathbf{x};\\
    \Vw^{\Theta}_{\Omega_\Lambda}[\phi_\Lambda] = \int_\Theta\int_{\Omega_\Lambda}G_{\kappa_s}(\mathbf{x}-\mathbf{y})(\kappa_s^{2}\alpha_\Lambda(\mathbf{y})-\beta_\Lambda(\mathbf{y}))\phi_\Lambda(\mathbf{y})\mathrm{d}\mathbf{y}\varphi(\mathbf{x})\mathrm{d}\mathbf{x}; \\
    \Kw^{\Theta}_{\Gamma_\star}[\psi_{\star}] = \int_{\Theta}\int_{\Gamma_\star} (\partial_{\mathbf{n}_\star(\mathbf{y})}G_{\kappa_s}(\mathbf{x}-\mathbf{y}))(\alpha_{\Gamma_{\star}}^-(\mathbf{y})-\alpha_{\Gamma_{\star}}^+(\mathbf{y}))\psi_{\star}(\mathbf{y})\mathrm{d}\mathbf{y}\varphi(\mathbf{x})\mathrm{d}\mathbf{x}; \\
    \Tw^{\Theta}_{\Omega_\Lambda}[\phi_\Lambda] = \int_\Theta\text{div}_\mathbf{x}\int_{\Omega_\Lambda}G_{\kappa_s}(\mathbf{x}-\mathbf{y})(\nabla_\mathbf{y}\alpha_\Lambda(\mathbf{y}))\phi_\Lambda(\mathbf{y})\mathrm{d}\mathbf{y}\varphi(\mathbf{x})\mathrm{d}\mathbf{x}; \\
    \fw^{\Theta} = \cte\int_\Theta\int_{\Omega_m}G_{\kappa_s}(\mathbf{x}-\mathbf{y})\rho_m(\mathbf{y})\mathrm{d}\mathbf{y}\varphi(\mathbf{x})\mathrm{d}\mathbf{x}.
\end{dcases}
\end{equation}
Here, $\Mw$, $\Vw$, $\Kw$, and $\Tw$ denote the weak form of scaled versions of the mass, single-layer, double-layer, and adjoint double-layer integral operators, respectively. The test functions are denoted by~$\varphi$, the volumetric basis functions by~$\phi$, and the surface basis functions by~$\psi$. Various indices were introduced to keep the operator definitions general. The subscript $\Lambda \in \{m,s\}$ indicates the volumetric domain. For example, $\alpha_m(\mathbf{x})$ indicates that the function $\alpha(\mathbf{x})$ is evaluated in $\Omega_m$. The subscript $\star$ in $\Gamma_{\star}$ indicates the dielectric interface. For the one-subdomain model, $\star \in \{m\}$ but $\star \in \{m,s\}$ in the layered geometry. The notation $\alpha_{\Gamma_\star}^\pm$ is consistent with the trace definition in Eq.~\eqref{eq:Phi_1_Interfaz} and indicates evaluation in the domain interior or exterior to the interface.

With this set of integral operators, the weak formulation of the VSIE~\eqref{eq:Ec_Previa3_1I} in the solute domain~$\Omega_m$ can be written as
\begin{equation}
    \label{eq:Ec_Final_1I}
    \Mw^{\Omega_m}[\phi_m] - \Vw^{\Omega_m}_{\Omega_m}[\phi_m] + \Tw^{\Omega_m}_{\Omega_m}[\phi_m] + \Kw^{\Omega_m}_{\Gamma_m}[\psi_m^{-}] = \epsilon_s^{-1} \fw^{\Omega_m},
\end{equation}
and the weak formulation at the interface~$\Gamma_m$ is given by
\begin{equation}
    \label{eq:Ec_Final_limite_1I}
    \Mw^{\Gamma_m}[\psi_m^{-}] - \Vw^{\Gamma_m}_{\Omega_m}[\phi_m] + \Tw^{\Gamma_m}_{\Omega_m}[\phi_m] + \Kw^{\Gamma_m}_{\Gamma_m}[\psi_m^{-}] = \epsilon_s^{-1} \fw^{\Gamma_m}.
\end{equation}
Notice that the weak formulations involve two sets of test and basis functions, volumetric functions in the solute domain~$\Omega_m$ and surface functions at the interface~$\Gamma_m$. Hence, Equations~\eqref{eq:Ec_Final_1I} and \eqref{eq:Ec_Final_limite_1I} can be combined into the system
\begin{equation}
    \label{eq:weakform_singleinterface}
    \begin{bmatrix}
        \Mw^{\Gamma_m}+\Kw_{\Gamma_m}^{\Gamma_m} &  -\Vw^{\Gamma_m}_{\Omega_m}+\Tw^{\Gamma_m}_{\Omega_m}\\
        \Kw_{\Gamma_m}^{\Omega_m} & \Mw^{\Omega_m}-\Vw^{\Omega_m}_{\Omega_m}+\Tw^{\Omega_m}_{\Omega_m}
    \end{bmatrix}
    \begin{bmatrix}
        \psi_m^{-} \\ \phi_m
    \end{bmatrix}=\frac{1}{\epsilon_s}
    \begin{bmatrix}
        \fw^{\Gamma_m} \\
        \fw^{\Omega_m}
    \end{bmatrix}
\end{equation}
of weak formulations. Selecting a consistent set of test and basis functions yields a discrete system that can be solved to obtain an approximation of the electrostatic potential.

\subsection{Two-Interface VSIE Formulation}
\label{sec:two-interface-vsie}

The VSIE method also applies to nested domains, such as the layered model comprising solute, intermediate, and solvent domains shown in Fig.~\ref{fig:2_Interfaces}. For brevity, we will not provide a full derivation but present the final equation. The derivation follows the same structure as in acoustics~\cite[Theorem~7]{aballay2026nested}. Precisely, the LPBE can be written as the VSIE
\begin{multline}
    \label{eq:Ec_Previa1_2I}
    (1 + \hat\alpha(\mathbf{x})) \phi(\mathbf{x}) -\int_{\Omega_m \cup \Omega_i} G_{\kappa_s}(\mathbf{x}-\mathbf{y}) \left(\kappa_s^{2}\alpha(\mathbf{y})-\beta(\mathbf{y})\right) \phi(\mathbf{y}) \mathrm{d}\mathbf{y} \\
    + \mathrm{div}_\mathbf{x} \int_{\Omega_m \cup \Omega_i} G_{\kappa_s}(\mathbf{x}-\mathbf{y}) \left(\nabla_\mathbf{y}\alpha(\mathbf{y})\right) \phi(\mathbf{y}) \mathrm{d}\mathbf{y} \\
    + \int_{\Gamma_m} \left(\partial_{\mathbf{n}_m(\mathbf{y})} G_{\kappa_s}(\mathbf{x}-\mathbf{y})\right) \left(\alpha_m-\alpha_i(\mathbf{y})\right) \psi_m^{-}(\mathbf{y}) \mathrm{d}\mathbf{y} \\
    + \int_{\Gamma_s} \left(\partial_{\mathbf{n}_s(\mathbf{y})} G_{\kappa_s}(\mathbf{x}-\mathbf{y})\right) \alpha_i(\mathbf{y}) \psi_s^{-}(\mathbf{y}) \mathrm{d}\mathbf{y} \\
    = \frac{1}{\epsilon_s}\cte \int_{\Omega_m} G_{\kappa_s}(\mathbf{x}-\mathbf{y}) \rho(\mathbf{y}) \mathrm{d}\mathbf{y}, \quad \mathbf{x}\in\mathbb{R}^3,
\end{multline}
where
\begin{equation}
    \hat\alpha(\mathbf{x}) = \begin{cases}
        \alpha_\Lambda(\mathbf{x}), & \mathbf{x} \in \Omega_\Lambda; \\
        \frac12\alpha_{\Gamma_\star}^-(\mathbf{x}) + \frac12\alpha_{\Gamma_\star}^+(\mathbf{x}), & \mathbf{x} \in \Gamma_\star;
    \end{cases}
\end{equation}
for $\Lambda \in \{m,i,s\}$ indicating the three subdomains and $\star \in \{m,s\}$ the two interfaces.

Writing the weak formulation of the VSIE at the subdomains $\Omega_i$ and $\Omega_m$ and the interfaces $\Gamma_s$ and $\Gamma_m$ yields the sytem
\begin{equation}
    \label{eq:weakform_twointerfaces}
    \begin{bmatrix}
        \Mw^{\Gamma_s}+\Kw_{\Gamma_s}^{\Gamma_s} &  -\Vw^{\Gamma_s}_{\Omega_i}+\Tw^{\Gamma_s}_{\Omega_i} & \Kw_{\Gamma_m}^{\Gamma_s} & -\Vw^{\Gamma_s}_{\Omega_m}+\Tw^{\Gamma_s}_{\Omega_m} \\
        \Kw_{\Gamma_s}^{\Omega_i} & \Mw^{\Omega_i}-\Vw^{\Omega_i}_{\Omega_i}+\Tw^{\Omega_i}_{\Omega_i}& \Kw_{\Gamma_m}^{\Omega_i} & -\Vw^{\Omega_i}_{\Omega_m}+\Tw^{\Omega_i}_{\Omega_m}\\
        \Kw_{\Gamma_s}^{\Gamma_m}& -\Vw^{\Gamma_m}_{\Omega_i}+\Tw^{\Gamma_m}_{\Omega_i} & \Mw^{\Gamma_m}+\Kw_{\Gamma_m}^{\Gamma_m} & -\Vw^{\Gamma_m}_{\Omega_m}+\Tw^{\Gamma_m}_{\Omega_m}\\
        \Kw_{\Gamma_s}^{\Omega_m} & -\Vw^{\Omega_m}_{\Omega_i}+\Tw^{\Omega_m}_{\Omega_i} & \Kw_{\Gamma_m}^{\Omega_m} & \Mw^{\Omega_m}-\Vw^{\Omega_m}_{\Omega_m}+\Tw^{\Omega_m}_{\Omega_m} \\
    \end{bmatrix}\\
    \begin{bmatrix}
        \psi_s^{-} \\ \phi_i \\ \psi_m^{-} \\ \phi_m
    \end{bmatrix}  =\frac{1}{\epsilon_s}
    \begin{bmatrix}
        \fw^{\Gamma_s} \\
        \fw^{\Omega_i} \\
        \fw^{\Gamma_m} \\
        \fw^{\Omega_m}
    \end{bmatrix}
\end{equation}
for the unknown electrostatic potential.

\subsection{Two-Interface VSIE–BEM Formulation}

The two-interface VSIE formulation from Section~\ref{sec:two-interface-vsie} uses a volume integral equation for both the intermediate layer and the solute domain. This volume-integral term is essential for modeling the heterogeneous properties of the intermediate layer, but this is not the case in the solute domain, where parameters are constant. Here, we will exploit this opportunity and derive a two-interface VSIE-BEM formulation that replaces the volume integral over the solute domain~$\Omega_m$ with surface integrals over the dielectric interface~$\Gamma_m$. For this purpose, we will derive a VSIE formulation for the solvent-intermediate domains $\Omega_s \cup \Omega_i$ and a BEM formulation for the solute domain $\Omega_m$. These independent formulations will be coupled at the dielectric interface $\Gamma_m$ via the interface conditions.

The proposed two-interface VSIE–BEM formulation will consider a decomposition of the dimensionless electrostatic potential $\phi(\mathbf{x})$, defined in Eq.~\eqref{eq:Phi_2_Interfaces}, into a BEM component $\phi_m(\mathbf{x})$ for $\mathbf{x} \in \Omega_m$ and a VSIE component $\phi_{si}(\mathbf{x})$ for $\mathbf{x} \in \Omega_{si}$, where $\Omega_{si} = \Omega_s \cup \Omega_i$.

\subsubsection{VSIE formulation in solvent-intermediate domain}

The design of the VSIE in the solvent-intermediate domain $\Omega_{si}$ will follow the process outlined in \cite{LH24, L24} for acoustics, rather than the above VSIE derivation. We start with the perturbed LPBE~\eqref{eq:Ec_Previa1_1I}, but restricted to $\Omega_{si}$. Then, we apply the general integral formulation given in \cite[Eq.~(3.10)]{sauter2010boundary} to obtain the representation formula
\begin{multline}
    \label{eq:Ec_Previa1_2IV_VSIE_BEM_Transitorio}
    \phi_{si}(\mathbf{x}) - \KS_{\Gamma_m(\kappa_s)}[\psi^{+}_m](\mathbf{x}) + \VS_{\Gamma_m(\kappa_s)}[\partial_{\mathbf{n}_m}\psi^{+}_m](\mathbf{x}) \\
    - \KS_{\Gamma_s(\kappa_s)}[\psi^{+}_s - \psi^{-}_s](\mathbf{x}) + \VS_{\Gamma_s(\kappa_s)}[\partial_{\mathbf{n}_s}\psi^{+}_s -\partial_{\mathbf{n}_s}\psi^{-}_s](\mathbf{x}) \\
    = \int_{\Omega_{si}} G_{\kappa_s}(\mathbf{x}-\mathbf{y}) \left(\mathrm{div}_\mathbf{y}\left(\alpha(\mathbf{y}) \nabla_\mathbf{y}\phi_{si}(\mathbf{y})\right) - \beta(\mathbf{y}) \phi_{si}(\mathbf{y})\right) \mathrm{d}\mathbf{y}, \quad \mathbf{x}\in\Omega_{si}.
\end{multline}
Notice that the convolution on the right-hand side does not include the point charges since $\rho(\mathbf{x}) = 0$ for $\mathbf{x} \in \Omega_{si}$. Here, $\alpha$ and $\beta$ are the material constrast as defined in Eqns.~\eqref{eq:Constaste_alfa}--\eqref{eq:Constaste_beta}, and
\begin{equation}
    \label{eq:Terminos_SL_DL}
    \begin{dcases}
        \VS_{\Gamma_\star(\kappa_s)}[\zeta](\mathbf{x}) = \int_{\Gamma_\star} G_{\kappa_s}(\mathbf{x}-\mathbf{y}) \zeta(\mathbf{y}) \mathrm{d}\mathbf{y}, & \mathbf{x} \in \mathbb{R}^3 \setminus \Gamma_\star; \\
        \KS_{\Gamma_\star(\kappa_s)}[\zeta](\mathbf{x}) = \int_{\Gamma_\star} (\partial_{\mathbf{n}_\star(\mathbf{y})} G_{\kappa_s}(\mathbf{x}-\mathbf{y})) \zeta(\mathbf{y}) \mathrm{d}\mathbf{y}, & \mathbf{x} \in \mathbb{R}^3 \setminus \Gamma_\star;
    \end{dcases}
\end{equation}
are the single-layer and double-layer potential operators, respectively, with the subscripts consistent with Eq.~\eqref{eq:Terminos_auxiliares}, and an arbitrary function $\zeta$ at the surface $\Gamma_\star$.

The left-hand side of the general integral formulation can be simplified by substituting the interface conditions on $\Gamma_s$, as given in Eq.~\eqref{eq:Ec_General_2_Interfaces}. That is, $\psi^{+}_s(\mathbf{y}) - \psi^{-}_s(\mathbf{y}) = 0$ and
\begin{equation*}
    \partial_{\mathbf{n}_{s}}\psi^{+}_s(\mathbf{y}) - \partial_{\mathbf{n}_s}\psi^{-}_s(\mathbf{y}) = \left(\frac{\epsilon_i(\mathbf{y})}{\epsilon_s} - 1\right) \partial_{\mathbf{n}_{s}}\psi^{-}_s(\mathbf{y}) = \alpha_i(\mathbf{y}) \partial_{\mathbf{n}_{s}}\psi^{-}_s(\mathbf{y})
\end{equation*}
for $\mathbf{y} \in \Gamma_s$. The volume integral on the right-hand side can be restricted to $\Omega_i$ because of the compact support of $\alpha$ and $\beta$. Consequently, Eq.~\eqref{eq:Ec_Previa1_2IV_VSIE_BEM_Transitorio} becomes
\begin{multline}
    \label{eq:Ec_Previa2_2IV_VSIE_BEM_Transitorio} 
    \phi_{si}(\mathbf{x}) - \KS_{\Gamma_m(\kappa_s)}[\psi^{+}_m](\mathbf{x}) + \VS_{\Gamma_m(\kappa_s)}[\partial_{\mathbf{n}_m}\psi^{+}_m](\mathbf{x})
    + \VS_{\Gamma_s(\kappa_s)}[\alpha_i \partial_{\mathbf{n}_s}\psi^{-}_s](\mathbf{x}) \\
    = \int_{\Omega_{i}} G_{\kappa_s}(\mathbf{x}-\mathbf{y}) \left(\mathrm{div}_\mathbf{y}\left(\alpha_i(\mathbf{y}) \nabla_\mathbf{y}\phi_i(\mathbf{y})\right) - \beta_i(\mathbf{y}) \phi_i(\mathbf{y})\right) \mathrm{d}\mathbf{y}, \quad \mathbf{x} \in \Omega_{si}.
\end{multline}
We can move the divergence out of the volume integral by applying \cite[Lemma~1.4.5]{L24}, which introduces new boundary terms. Hence,
\begin{multline}                \label{eq:Ec_Previa3_2IV_VSIE_BEM_Transitorio} 
    \phi_{si}(\mathbf{x}) - \KS_{\Gamma_m(\kappa_s)}[\psi^{+}_m](\mathbf{x}) + \VS_{\Gamma_m(\kappa_s)}[\partial_{\mathbf{n}_m}\psi^{+}_m](\mathbf{x}) + \VS_{\Gamma_s(\kappa_s)}[\alpha_i \partial_{\mathbf{n}_s}\psi^{-}_s](\mathbf{x}) \\
    = \mathrm{div}_\mathbf{x} \int_{\Omega_{i}} G_{\kappa_s}(\mathbf{x}-\mathbf{y}) \alpha_i(\mathbf{y}) \nabla_\mathbf{y}\phi_{i}(\mathbf{y}) \mathrm{d}\mathbf{y} - \int_{\Omega_{i}} G_{\kappa_s}(\mathbf{x}-\mathbf{y}) \beta_i(\mathbf{y}) \phi_{i}(\mathbf{y}) \mathrm{d}\mathbf{y} \\ + \int_{\Gamma_s} G_{\kappa_s}(\mathbf{x}-\mathbf{y}) \alpha_i(\mathbf{y}) \nabla_\mathbf{y}\phi_{i}(\mathbf{y}) \cdot \mathbf{n}_s(\mathbf{y}) \mathrm{d}\mathbf{y} - \int_{\Gamma_m} G_{\kappa_s}(\mathbf{x}-\mathbf{y}) \alpha_i(\mathbf{y}) \nabla_\mathbf{y}\phi_{i}(\mathbf{y}) \cdot \mathbf{n}_m(\mathbf{y}) \mathrm{d}\mathbf{y} , \quad \mathbf{x}\in\Omega_{si},
\end{multline}
where the new integral over $\Gamma_s$ on the right-hand side cancels with $\VS_{\Gamma_s(\kappa_s)}[\alpha_i \partial_{\mathbf{n}_s}\psi^{-}_s](\mathbf{x})$ on the left-hand side. Furthermore, the new integral on $\Gamma_m$ can be joined with $\VS_{\Gamma_m(\kappa_s)}[\alpha_i \partial_{\mathbf{n}_m}\psi^{+}_m](\mathbf{x})$ on the left-hand side by introducing the contrast function
\begin{equation}
    \mu_1(\mathbf{y}) = (1 + \alpha_i(\mathbf{y})) = \epsilon_i(\mathbf{y})/\epsilon_s \quad \text{ for } \mathbf{y} \in \Gamma_m.
\end{equation}
With \cite[Theorem 5]{aballay2026nested}, we can move the gradient on the unknown $\phi_i$ towards the known material functions. This will again introduce new boundary integrals. After applying this calculus theorem and evaluating in the $\Omega_i$ domain, Equation~\eqref{eq:Ec_Previa3_2IV_VSIE_BEM_Transitorio} is equivalent to
\begin{multline}
    \label{eq:Ec_Previa4_2IV_VSIE_BEM_Transitorio} 
    \left(1 + \alpha_i(\mathbf{x})\right) \phi_{i}(\mathbf{x}) - \KS_{\Gamma_m(\kappa_s)}[\psi^{+}_m](\mathbf{x}) + \VS_{\Gamma_m(\kappa_s)}[\mu_1\partial_{\mathbf{n}_m}\psi^{+}_m](\mathbf{x}) 
    \\
    - \int_{\Omega_i} G_{\kappa_s}(\mathbf{x}-\mathbf{y}) (\kappa_s^{2}\alpha_i(\mathbf{y})-\beta_i(\mathbf{y})) \phi_i(\mathbf{y}) \mathrm{d}\mathbf{y} 
    + \mathrm{div}_\mathbf{x} \int_{\Omega_i} G_{\kappa_s}(\mathbf{x}-\mathbf{y})(\nabla_\mathbf{y}\alpha_i(\mathbf{y})) \phi_i(\mathbf{y}) \mathrm{d}\mathbf{y} \\ - \KS_{\Gamma_m(\kappa_s)}[\alpha_i\psi^{+}_m](\mathbf{x})
    + \KS_{\Gamma_s(\kappa_s)}[\psi^{-}_m](\mathbf{x}) = 0, \quad \mathbf{x}\in\Omega_i.
\end{multline}
Joining common terms leads to
\begin{multline}
    \label{eq:Ec_Previa4_2IV_VSIE_BEM_Transitorio-new}
    \left(1 + \alpha_i(\mathbf{x})\right) \phi_{i}(\mathbf{x}) - \KS_{\Gamma_m(\kappa_s)}[\mu_1\psi^{+}_m](\mathbf{x}) + \VS_{\Gamma_m(\kappa_s)}[\mu_1\partial_{\mathbf{n}_m}\psi^{+}_m](\mathbf{x}) + \KS_{\Gamma_s(\kappa_s)}[\psi^{-}_m](\mathbf{x}) \\
    - \int_{\Omega_i} G_{\kappa_s}(\mathbf{x}-\mathbf{y}) (\kappa_s^{2}\alpha_i(\mathbf{y})-\beta_i(\mathbf{y})) \phi_i(\mathbf{y}) \mathrm{d}\mathbf{y} \\ 
    + \text{div}_\mathbf{x} \int_{\Omega_i} G_{\kappa_s}(\mathbf{x}-\mathbf{y})(\nabla_\mathbf{y}\alpha_i(\mathbf{y})) \phi_i(\mathbf{y}) \mathrm{d}\mathbf{y}
    = 0, \quad \mathbf{x}\in\Omega_i.
\end{multline}
We will write a weak formulation for this integral equation, and then solve it numerically via Galerkin discretization. For convenience, we introduce the auxiliary operators
\begin{equation}
    \label{eq:Terminos_auxiliares_2}
    \begin{cases}
        \MwB^{\Gamma_\star}[\zeta] = \int_{\Gamma_\star}\zeta(\mathbf{x})\varphi(\mathbf{x})\mathrm{d}\mathbf{x}; \\
        \VwB^\Theta_{\Gamma_\star}[\zeta] = \int_\Theta\VS_{\Gamma_\star}[\zeta(\mathbf{y})](\mathbf{x})\varphi(\mathbf{x})\mathrm{d}\mathbf{x}; \\
        \KwB^\Theta_{\Gamma_\star}[\zeta] = \int_{\Theta}\KS_{\Gamma_\star}[\zeta(\mathbf{y})](\mathbf{x})\varphi(\mathbf{x})\mathrm{d}\mathbf{x};
    \end{cases}
\end{equation}
which are related to the mass, single-layer, and double-layer integral operators. Writing the weak formulation of Eq.~\eqref{eq:Ec_Previa4_2IV_VSIE_BEM_Transitorio} in $\Omega_i$ and collecting similar terms yields
\begin{multline}
    \label{eq:Ec_2IV_VSIE_BEM}
    \Mw^{\Omega_i}[\phi_i] - \KwB_{\Gamma_m(\kappa_s)}^{\Omega_i}[\mu_1 \psi^{+}_m] + \VwB_{\Gamma_m(\kappa_s)}^{\Omega_i}[\mu_1 \partial_{\mathbf{n}_m}\psi^{+}_m] + \Kw^{\Omega_i}_{\Gamma_s(\kappa_s)}[\psi_s^{-}] \\
    - \Vw^{\Omega_i}_{\Omega_i(\kappa_s)}[\phi_i] + \Tw^{\Omega_i}_{\Omega_i(\kappa_s)}[\phi_i] = 0,
\end{multline}
a VSIE formulation for the intermediate layer.

\subsubsection{BEM formulation in solute domain}

As the solute domain has constant parameters, we can apply the general integral formulation given in \cite[Eq.~(3.10)]{sauter2010boundary} to the LPBE~\eqref{eq:Ec_General_2_Interfaces} in $\Omega_m$. That is,
\begin{multline}
    \label{eq:Ec_Final_2IB_VSIE_BEM} 
    \phi_m(\mathbf{x}) + \KS_{\Gamma_m(\kappa_m)}[\psi^{-}_m](\mathbf{x}) - \VS_{\Gamma_m(\kappa_m)}[\partial_{\mathbf{n}_m}\psi^{-}_m](\mathbf{x}) \\
    = \frac{1}{\epsilon_m}\cte \int_{\Omega_m} G_{\kappa_m}(\mathbf{x}-\mathbf{y}) \rho_m(\mathbf{y}) \mathrm{d}\mathbf{y}, \quad \mathbf{x} \in \Omega_m,
\end{multline}
represents the electrostatic potential $\phi_m$ in the solute domain. Applying the interior trace to $\Gamma_m$ and writing the weak formulation yields 
\begin{equation}
    \label{eq:Ec_Final_limite_2IB_VSIE_BEM}
    \frac{1}{2}\MwB^{\Gamma_m}[\psi_m^{-}] + \KwB_{\Gamma_m(\kappa_m)}^{\Gamma_m}[\psi^{-}_m] - \VwB_{\Gamma_m(\kappa_m)}^{\Gamma_m}[\partial_{\mathbf{n}_m}\psi^{-}_m] = \epsilon_m^{-1} \fw_{(\kappa_m)}^{\Gamma_m},
\end{equation}
where the subscripts $(\kappa_m)$ emphasize the fact that the Green's function inside the integral operators uses $\kappa_m$ as parameter.

\subsubsection{Coupled VSIE-BEM formulation}

We have separate VSIE and BEM formulations for the intermediate and solute domains, which must be coupled to close the system. We will use the interface conditions~\eqref{eq:Ec_General_2_Interfaces} at $\Gamma_m$ to eliminate the exterior traces from the VSIE~\eqref{eq:Ec_2IV_VSIE_BEM}. Precisely,
\begin{multline}
    \label{eq:Ec_Final_2IV_VSIE_BEM}
    \Mw^{\Omega_i}[\phi_i] - \KwB_{\Gamma_m(\kappa_s)}^{\Omega_i}[\mu_1 \psi^{-}_m] + \VwB_{\Gamma_m(\kappa_s)}^{\Omega_i}[\mu_1 \mu_2 \partial_{\mathbf{n}_m}\psi^{-}_m] + \Kw^{\Omega_i}_{\Gamma_s(\kappa_s)}[\psi_s^{-}] \\
    - \Vw^{\Omega_i}_{\Omega_i(\kappa_s)}[\phi_i] + \Tw^{\Omega_i}_{\Omega_i(\kappa_s)}[\phi_i] = 0 \quad \text{in } \Omega_i,
\end{multline}
where
\begin{equation}
    \mu_2(\mathbf{y})= \frac{\epsilon_m}{\epsilon_i(\mathbf{y})} \quad \text{ for } \mathbf{y} \in \Gamma_m.
\end{equation}
Furthermore, taking the Dirichlet trace of the VSIE~\eqref{eq:Ec_Previa4_2IV_VSIE_BEM_Transitorio} from $\Omega_i$ towards the surfaces $\Gamma_s$ and $\Gamma_m$, substituting the interface conditions, and taking the weak formulation yields
\begin{multline}
    \label{eq:Ec_Final_limite1_2IV_VSIE_BEM}
    \Mw^{\Gamma_s}[\psi_s^-] - \KwB_{\Gamma_m(\kappa_s)}^{\Gamma_s}[\mu_1 \psi^{-}_m] + \VwB_{\Gamma_m(\kappa_s)}^{\Gamma_s}[\mu_1 \mu_2 \partial_{\mathbf{n}_m}\psi^{-}_m] + \Kw^{\Gamma_s}_{\Gamma_s(\kappa_s)}[\psi_s^{-}] \\
    - \Vw^{\Gamma_s}_{\Omega_i(\kappa_s)}[\phi_i] + \Tw^{\Gamma_s}_{\Omega_i(\kappa_s)}[\phi_i] = 0 \quad \text{on } \Gamma_s,
\end{multline}
and
\begin{multline}
    \label{eq:Ec_Final_limite2_2IV_VSIE_BEM}
    \frac12 \MwB^{\Gamma_m}[\mu_1 \psi_m^-] - \KwB_{\Gamma_m(\kappa_s)}^{\Gamma_m}[\mu_1 \psi^{-}_m] + \VwB_{\Gamma_m(\kappa_s)}^{\Gamma_m}[\mu_1 \mu_2 \partial_{\mathbf{n}_m}\psi^{-}_m] + \Kw^{\Gamma_m}_{\Gamma_s(\kappa_s)}[\psi_s^{-}] \\
    - \Vw^{\Gamma_m}_{\Omega_i(\kappa_s)}[\phi_i] + \Tw^{\Gamma_m}_{\Omega_i(\kappa_s)}[\phi_i] = 0 \quad \text{on } \Gamma_m,
\end{multline}
where we used the jump relations of the integral operators.

\subsubsection{Linear System}

Finally, combining Equations \eqref{eq:Ec_Final_limite_2IB_VSIE_BEM}, \eqref{eq:Ec_Final_2IV_VSIE_BEM}, \eqref{eq:Ec_Final_limite1_2IV_VSIE_BEM} and \eqref{eq:Ec_Final_limite2_2IV_VSIE_BEM}, the resulting system of weak formulations reads
\begin{multline}
\label{eq:weakform_vsiebem}
\begin{bmatrix}
\Mw^{\Gamma_s}+\Kw_{\Gamma_s(\kappa_s)}^{\Gamma_s} &  -\Vw^{\Gamma_s}_{\Omega_i(\kappa_s)}+\Tw^{\Gamma_s}_{\Omega_i(\kappa_s)} & -\KwB_{\Gamma_m(\kappa_s)}^{\Gamma_s}\mu_1 & \VwB_{\Gamma_m(\kappa_s)}^{\Gamma_s}\mu_1\mu_2 \\
\Kw_{\Gamma_s(\kappa_s)}^{\Omega_i} & \Mw^{\Omega_i}-\Vw^{\Omega_i}_{\Omega_i(\kappa_s)}+\Tw^{\Omega_i}_{\Omega_i(\kappa_s)}& -\KwB_{\Gamma_m(\kappa_s)}^{\Omega_i}\mu_1 & \VwB_{\Gamma_m(\kappa_s)}^{\Omega_i}\mu_1\mu_2\\
\Kw_{\Gamma_s(\kappa_s)}^{\Gamma_m}& -\Vw^{\Gamma_m}_{\Omega_i(\kappa_s)}+\Tw^{\Gamma_m}_{\Omega_i(\kappa_s)} & \frac{1}{2}\MwB^{\Gamma_m}\mu_1-\KwB_{\Gamma_m(\kappa_s)}^{\Gamma_m}\mu_1 & \VwB_{\Gamma_m(\kappa_s)}^{\Gamma_m}\mu_1\mu_2\\
0 & 0 & \frac{1}{2}\MwB^{\Gamma_m}+\KwB_{\Gamma_m(\kappa_m)}^{\Gamma_m} & -\VwB_{\Gamma_m(\kappa_m)}^{\Gamma_m} \\
\end{bmatrix}\\ \cdot
\begin{bmatrix}
\psi_s^{-} \\ \phi_i \\ \psi_m^{-} \\ \partial_{\mathbf{n}_m}\psi_m^{-}
\end{bmatrix}  =\frac{1}{\epsilon_m}
\begin{bmatrix}
0 \\
0 \\
0 \\
\fw^{\Gamma_m}_{(\kappa_m)}
\end{bmatrix}
\end{multline}
for a set of unknowns on the dielectric interfaces $\Gamma_s$ and $\Gamma_m$ and the intermediate layer $\Omega_i$. Notice that this coupled VSIE-BEM formulation has no degrees of freedom in the solute domain. After solving this system, the electrostatic potential in the solvent and solute domains can be calculated with the representation formulas~\eqref{eq:Ec_Previa1_2IV_VSIE_BEM_Transitorio} and \eqref{eq:Ec_Final_2IB_VSIE_BEM}, respectively.

\subsection{Numerical discretization}
\label{sec:numericaldiscretization}

The VSIE methodology yields systems of volume and surface integral equations. Their weak formulations are provided in Equations~\eqref{eq:weakform_singleinterface}, \eqref{eq:weakform_twointerfaces} and \eqref{eq:weakform_vsiebem}. To obtain a discrete system, one needs to select a grid, basis functions, and test functions for the subdomains and the interfaces.

The geometries of the solute and intermediate regions are created from the locations of the point charges and the molecular surface definitions of $\Gamma_m$ and $\Gamma_s$, which are detailed later. Then, we create a rectangular box of size $l_x \times l_y \times l_z$ that encloses the entire geometry $\Omega_m \cup \Gamma_m \cup \Omega_i \cup \Gamma_s$. A hexahedral mesh is created by partitioning the box into $N_x \times N_y \times N_z$ cuboids of size $\Delta_x \times \Delta_y \times \Delta_z$. We also refer to these mesh elements as voxels. A geometric segmentation algorithm detects if the centroid of each voxel is located in $\Omega_s$, $\Omega_i$, or $\Omega_m$.

\begin{figure}[htbp]
    \centering
    \includegraphics[width=\textwidth]{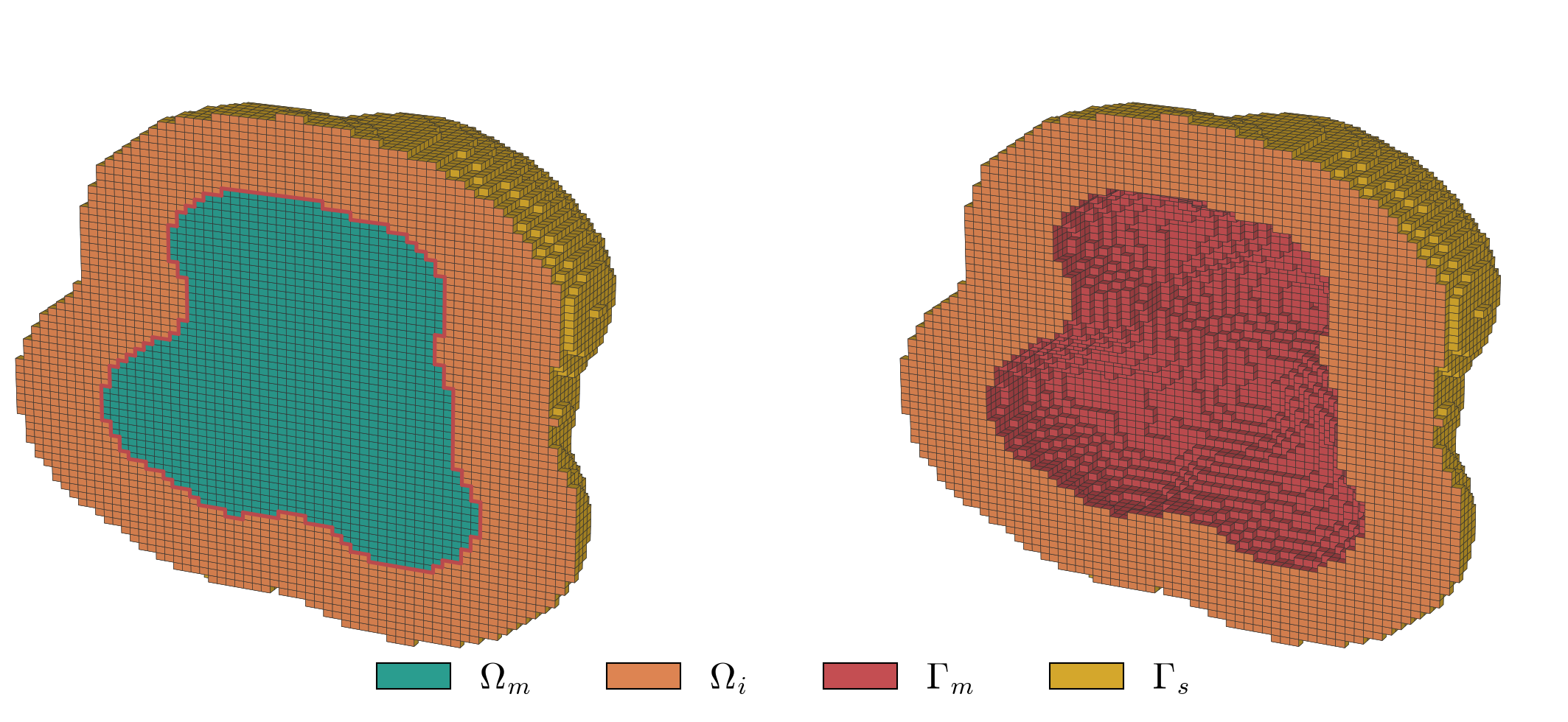}
    \caption{A visualization of a voxel mesh for an arginine molecule. The colors represent the subdivision of the mesh into partitions for the solute domain~$\Omega_m$, intermediate layer~$\Omega_i$, interior interface~$\Gamma_m$, and exterior interface~$\Gamma_s$. Only one half of the arginine geometry is depicted to visualize the interior. Left: mesh for the two-interface VSIE model. Right: mesh for the VSIE-BEM model.}
    \label{fig:mesh:arginine}
\end{figure}

The surface mesh at $\Gamma_m$ and $\Gamma_s$ must match the volumetric mesh. Hence, we detect the voxel faces that connect voxels in different volumetric subdomains. The union of voxel faces between $\Omega_s$ and $\Omega_i$ form the surface grid for $\Gamma_s$, and similarly for $\Gamma_m$ between $\Omega_i$ and $\Omega_m$. Figure~\ref{fig:mesh:arginine} presents an example voxel mesh for the molecular structure of arginine, along with its segmentation.

The weak formulation is discretized with collocation~\cite{aballay2026nested}, meaning that the test functions are Dirac delta distributions at the centroids of the voxels and their faces for the volume and surface meshes, respectively. The basis functions are piecewise constant (P0) functions with local support in a specific voxel or face. The integrals with singular kernels are evaluated with a quasi-analytic expression~\cite{groth2021accelerating}. Finally, the linear system will be solved using the generalized minimum residual (GMRES) method with no restarts and a relative termination criterion of $10^{-5}$.

\subsection{Solvation Energy}

The VSIE method provides an approximation of the electrostatic potential in each grid element. From this information, we will calculate the solvation energy and treat it as the quantity of interest. Specifically, the solvation energy is given by
\begin{equation}
    \Delta G_\mathrm{Sol} = \frac{1}{2}\ccte\sum_{k=1}^{N}Q_k\phi_{r}(\mathbf{x}_k).
\end{equation}
The reaction potential $\phi_r$ is the difference between the total electrostatic potential $\phi_m$ and the Coulomb potential $\phi_c = \epsilon_m^{-1}\fw_{(\kappa_m)}^{\Gamma_m}$. It can be calculated with the representation formula in Equation~\eqref{eq:Ec_Final_2IB_VSIE_BEM} as
\begin{equation}
    \phi_{r}(\mathbf{x}) =\VS_{\Gamma_m(\kappa_m)}\partial_{\mathbf{n}_m}\psi_m^{-}(\mathbf{x})-\KS_{\Gamma_m(\kappa_m)}\psi_m^{-}(\mathbf{x}), \quad \mathbf{x} \in \Omega_m.
\end{equation}
In the case of the VSIE-BEM formulation, the surface potentials $\psi_m^-$ and $\partial_{\mathbf{n}_m}\psi_m^-$ can be retrieved directly from the VSIE solution at $\Gamma_m$. However, for the one- and two-interface VSIE formulations, only the surface potential $\psi_m^-$ is readily available. The normal derivative will be recovered by solving the boundary integral equation
\begin{equation}
\begin{bmatrix}
\VwB_{\Gamma_m(\kappa_m)}^{\Gamma_m} \\
\end{bmatrix}\cdot
\begin{bmatrix}
\partial_{\mathbf{n}_m}\psi_m^{-}(\mathbf{x})
\end{bmatrix}  =
\begin{bmatrix}\big(\frac{1}{2}\tilde{M}^{\Gamma_m}+\KwB_{\Gamma_m(\kappa_m)}^{\Gamma_m}\big)\psi_m^{-}(\mathbf{x})  
-\epsilon_m^{-1}\fw_{(\kappa_m)}^{\Gamma_m}
\end{bmatrix},
\end{equation}
which follows directly from Equation~\eqref{eq:Ec_Final_limite_2IB_VSIE_BEM}.

\section{Results}

This section presents the numerical results for the VSIE method applied to the LPBE system. We start by verifying  VSIE against analytical solutions and a coupled FEM-BEM implementation on a sphere and arginine. Then, we calculate the solvation energy of larger biomolecular systems, considering constant and spatially varying physical parameters in the intermediate layer.

\subsection{Benchmark configuration}

Unless otherwise stated, the physical parameters are set to dielectric constants of $\epsilon_m=4[-]$ and $\epsilon_s=80[-]$ for the solute and solvent regions, respectively. The solvent is characterized by a Debye–Hückel parameter of $\kappa_s=0.125$ [\AA${}^{-1}$], whereas $\kappa_m=0$ [\AA${}^{-1}$] is assumed in the solute region.

The VSIE solutions will be verified against established methodologies. For a sphere with a single interface at the dielectric jump (see Figure~\ref{fig:1_Interfaz}), we will use Kirkwood's analytical solution~\cite{kirkwood1934theory}, a coupled BEM system~\cite{search2022towards}, and a FEM-BEM solution~\cite{guerrero2025some}. The results for the layered model in Figure \ref{fig:2_Interfaces}, with two interfaces, will be compared against BEM calculations when the material properties are piecewise constant, and FEM-BEM solutions. Specifically, with constant parameters in the intermediate domain $\Omega_i$, we can use a coupled BEM formulation at both interfaces, which we call the BEM-BEM-BEM formulation~\cite{guerrero2025some}. When the parameters in $\Omega_i$ are heterogeneous, a BEM formulation for $\Omega_s$ and $\Omega_m$ is coupled with a FEM at $\Omega_i$, yielding a BEM-FEM-BEM formulation~\cite{guerrero2025some}. These formulations will use a tetrahedral mesh at $\Omega_i$ and a triangular surface grid at $\Gamma_s$ and $\Gamma_m$.

\subsection{Verification on a Sphere}

The proposed VSIE formulations are first verified using a spherical test case, which provides an analytical solution for the electrostatic potential and the corresponding solvation energy. This benchmark allows evaluation of the numerical accuracy of different VSIE formulations before applying them to realistic biomolecular systems.

\subsubsection{Single-domain model}

Let us consider a spherical domain $\Omega_m$ with an interface $\Gamma_m$ of radius 2 [\AA] centered around the global origin. A unit point charge of 1~$[e_c]$ is placed at the center of the sphere. Under these conditions, the electrostatic potential has an analytical solution, allowing the numerical error to be evaluated exactly. We will perform a mesh convergence study to assess the numerical error of the various formulations. Different uniform hexahedral meshes will be generated at various mesh resolutions. Here, we consider the voxel side length $\Delta_x = \Delta_y = \Delta_z$ as the mesh resolution of the uniform grid (see Section~\ref{sec:numericaldiscretization}). We will also include the layered model formulations in these benchmarks by considering an intermediate domain with properties identical to those of the exterior solvent domain. For this purpose, we place a spherical $\Gamma_s$ at 5 [\AA] from the origin.

\begin{figure}[htbp]
    \centering
    \includegraphics[scale=0.33]{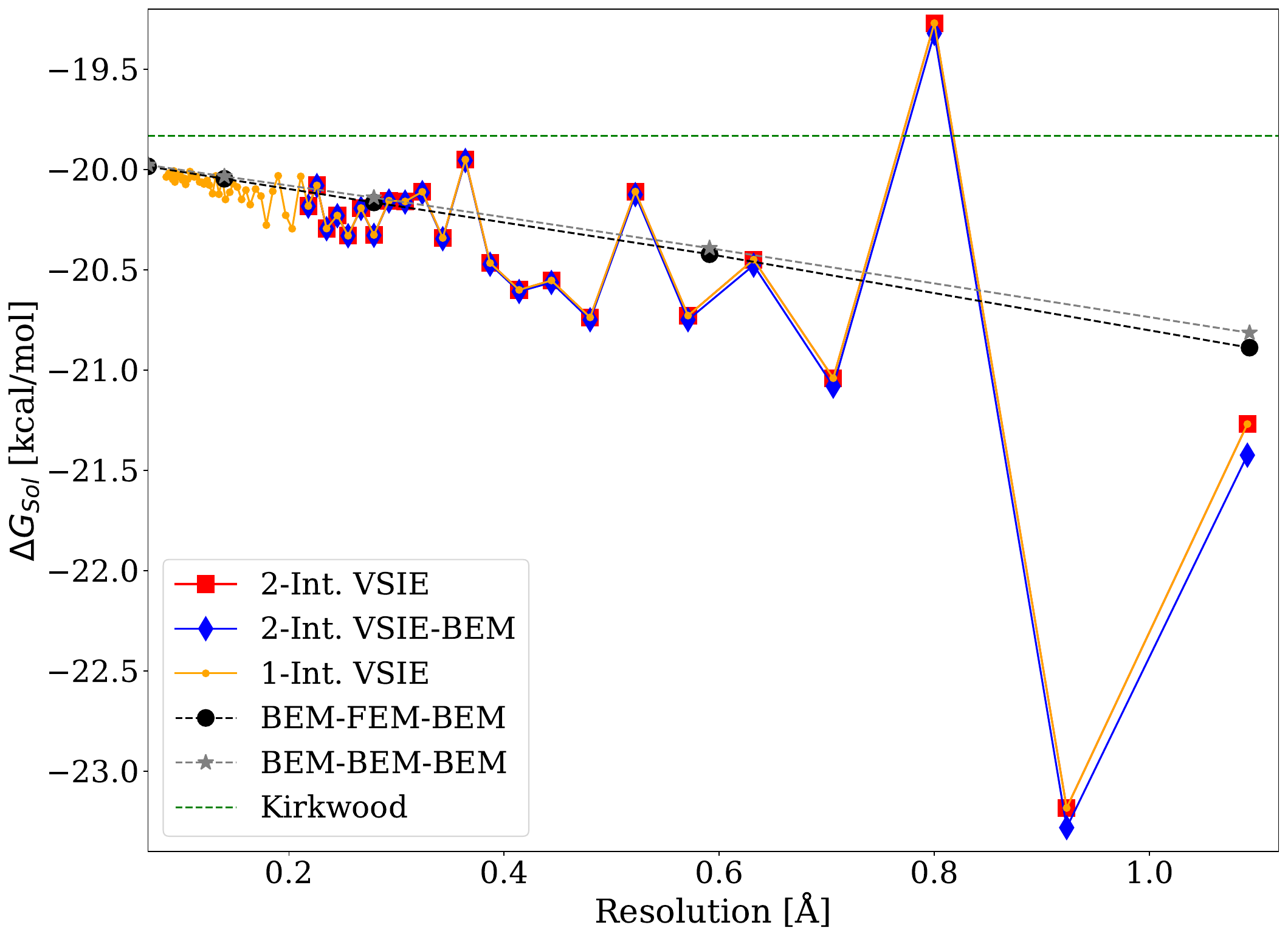}
    \caption{The solvation energy of a spherical domain computed using different numerical methods. The meshes are increasingly fine, with their characteristic mesh size given as the resolution in \AA.}
    \label{fig:refvsE_Esfera1}
\end{figure}

Figure~\ref{fig:refvsE_Esfera1} shows the solvation energies calculated with the different computational models. Notice that the results of the three VSIE variants are almost identical, confirming the consistency of the proposed methodology. Furthermore, it is worth noting that the one-interface VSIE formulation can be computed using finer voxel resolutions because it is less memory-intensive for this specific test geometry.

The results of the VSIE variants also converge to those obtained via the BEM and BEM-FEM-BEM numerical methods as the grid is refined. This verifies our computational approach. Furthermore, the numerical results converge towards the analytical solution of the Born model, which yields a solvation energy of $-19.832$~[kcal/mol]. The finest meshes for this benchmark were a voxel resolution of $0.086$ [\AA] for the one-interface VSIE and $0.218$~[\AA] for the two-interface VSIE and VSIE-BEM formulations. The computed solvation energies are $-20.037$~[kcal/mol] and $-20.182$~[kcal/mol], yielding relative errors of $1.04\%$ and $1.77\%$ for the single subdomain and layered subdomains problems, respectively. This demonstrates the convergence of the numerical solutions toward the analytical value as the voxel resolution decreases.

\subsubsection{Layered model}

\begin{figure}[htbp]
    \centering
    \includegraphics[scale=0.33]{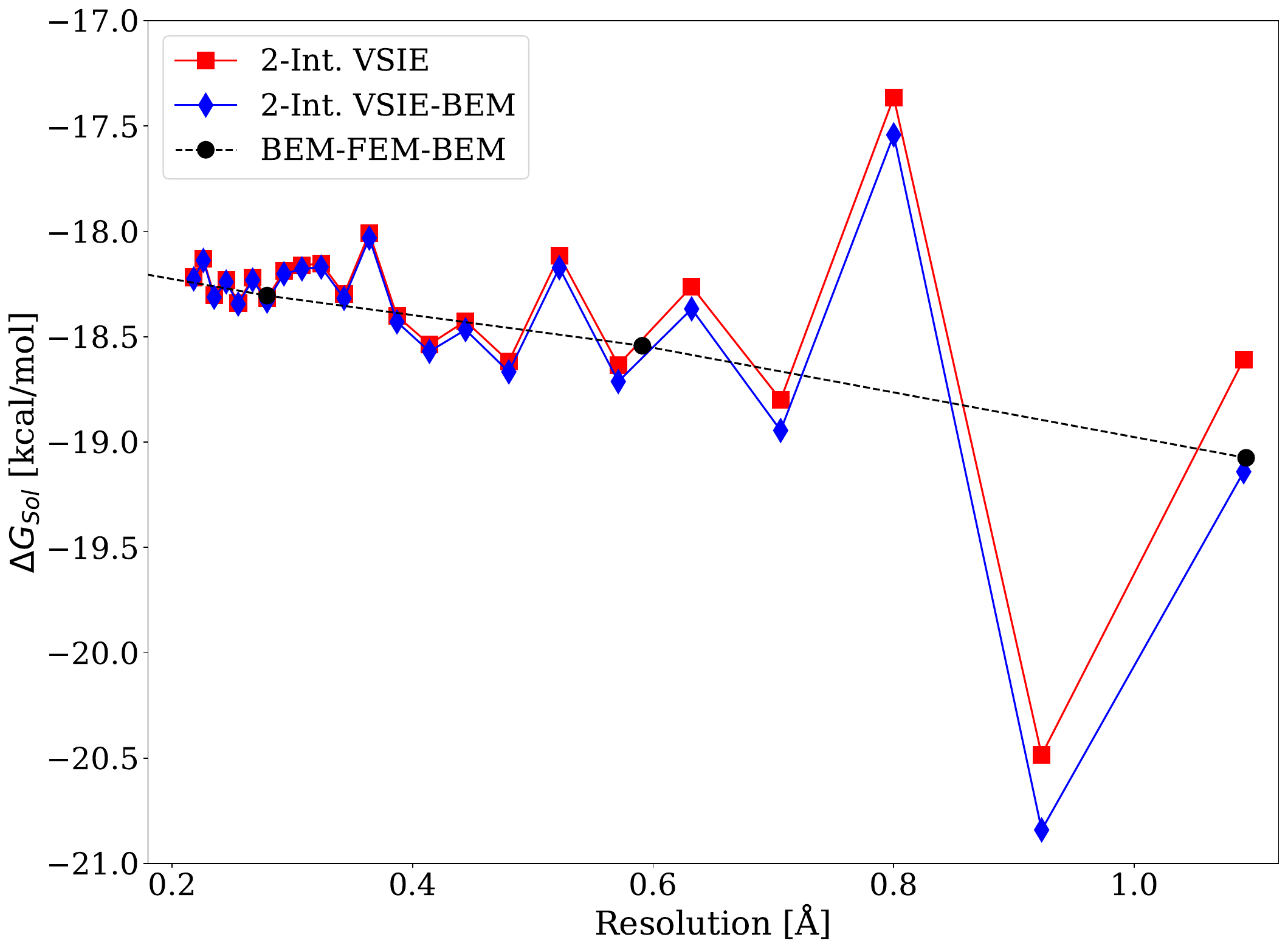}
    \caption{The solvation energy of a layered model of a sphere, with piecewise constant parameters in the solvent, intermediate, and solute domains. The results are computed using the VSIE, VSIE-BEM, and BEM-FEM-BEM methods at increasingly fine meshes. Their characteristic mesh sizes are given as the resolution in \AA.}
    \label{fig:refvsE_Esfera2}
\end{figure}

Let us now consider a layered model with piecewise constant material properties. We will use spherical interfaces $\Gamma_m$ and $\Gamma_s$ of radius 2 and 5~[\AA], respectively. Both are centered at the global origin. We choose $\epsilon_i=20[-]$ and $\kappa_i=0.06$[Å${}^{-1}$] in the intermediate layer. For this model, the one-interface VSIE is not valid. Hence, we compare the proposed two-interface VSIE and VSIE-BEM formulations against a benchmark solution obtained using the BEM-FEM-BEM algorithm. The results of a mesh convergence study are presented in Figure~\ref{fig:refvsE_Esfera2}.

The numerical results again confirm the convergence of the VSIE methodology with mesh refinement. As the voxels become smaller, the solvation energies from the two-layer VSIE formulations approach the numerical result of the BEM-FEM-BEM algorithm. The large numerical errors at the coarse meshes are likely due to the poor geometric representation of a sphere by a hexahedral mesh. In any case, the numerical solutions are already consistent at a mesh size of 0.5~\AA, a commonly used resolution to compute energies with the LPBE \cite{sorensen2014comprehensive}.

\subsection{Biomolecular Systems}

Let us consider several realistic geometries of biomolecular systems to assess the computational performance of the proposed VSIE methodology.

\subsubsection{Piecewise-constant physical parameters}
\label{sec:results:arginine:constant}

As a first realistic example of molecular geometry, let us consider arginine, an amino acid composed of 36 atoms. In this case, the molecular surface ($\Gamma_m$) corresponds to the solvent-excluded surface (SES) \cite{connolly1983analytical}, generated by rolling a water-sized spherical probe (1.5 \AA~radius) around the solute molecule and tracking the contact points. The outer surface ($\Gamma_s$) is also SES-type, but built on atoms with a radius inflated by 3 \AA. Both $\Gamma_m$ and $\Gamma_s$ were generated with Nanoshaper \cite{decherchi2013general}. We select $\epsilon_i = 20$[-] and $\kappa_i=0.06$[\AA${}^{-1}$] in the intermediate layer. See Figure~\ref{fig:mesh:arginine} for an example voxel mesh for arginine.

\begin{figure}[htbp]
    \centering
    \includegraphics[scale=0.33]{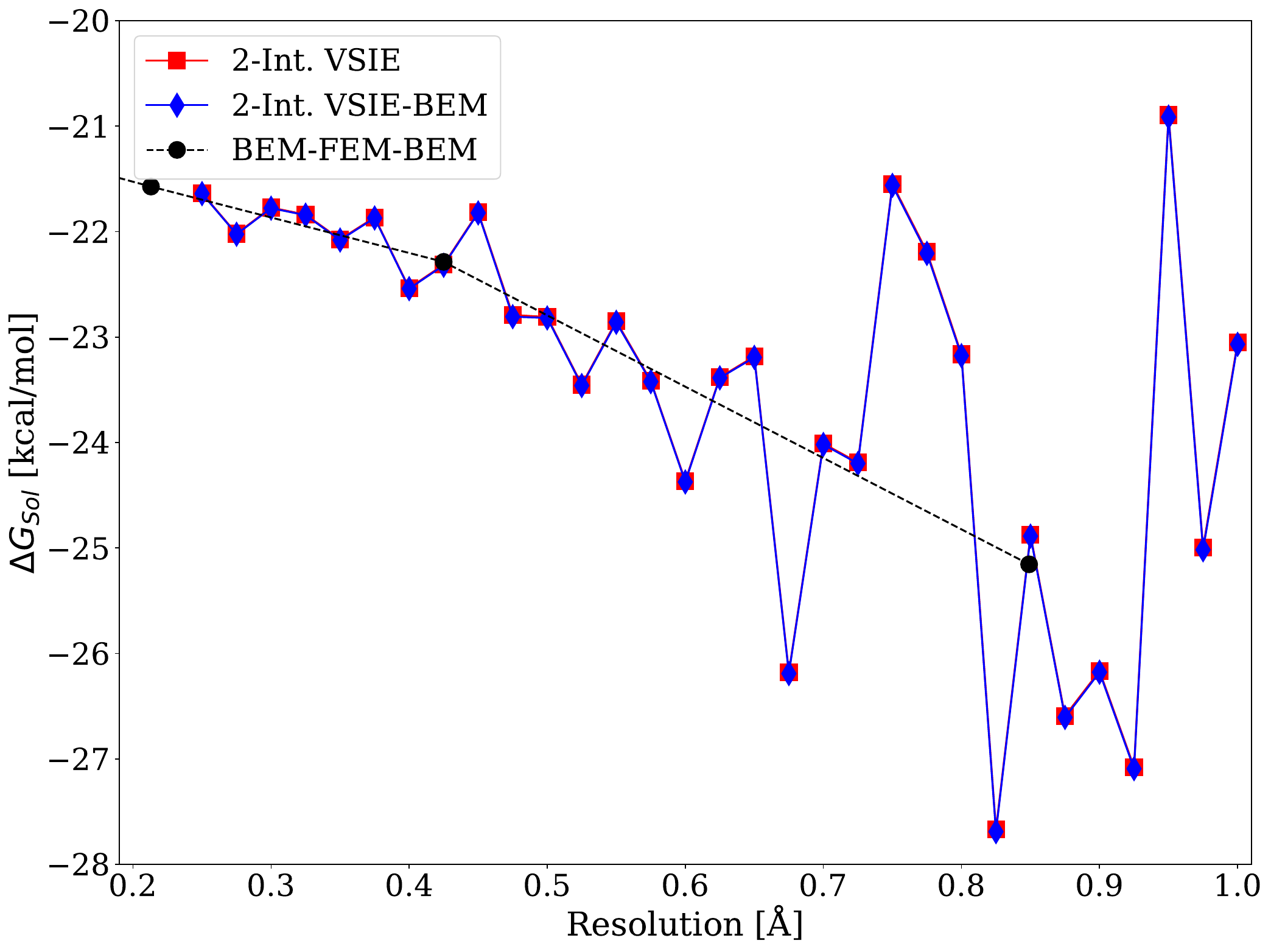}
    \caption{The solvation energy of an arginine molecule with constant parameters in the intermediate layer, computed using the VSIE, VSIE-BEM, and FEM-BEM formulations on refined meshes.}
    \label{fig:refvsE_Arginina1}
\end{figure}

The results presented in Figure~\ref{fig:refvsE_Arginina1} confirm that the two-interface VSIE and the VSIE-BEM converge with respect to mesh refinement. Both formulations produce almost identical solvation energies at the same voxel resolution. This is expected, as they solve the same physical model using different numerical formulations. Furthermore, the VSIE models are consistent with the solvation energies calculated with the BEM-FEM-BEM method. These results confirm the VSIE's capability to accurately simulate electrostatic models on a realistic molecular system.

\subsubsection{Linearly varying physical parameters}

A key feature of the VSIE formulation is its ability to handle heterogeneous values of permittivity and inverse Debye length, whereas conventional BEM formulations are restricted to piecewise-constant material properties. Let us showcase this feature by considering parameters that vary linearly in the intermediate layer. Specifically, instead of prescribing constant values, the dielectric permittivity $\epsilon_i$ and the inverse Debye length $\kappa_i$ are defined as linearly varying functions within the intermediate domain, reaching values of $\epsilon_m$ and $\kappa_m$ at $\Gamma_m$ and values of $\epsilon_s$ and $\kappa_s$ at $\Gamma_s$. See Appendix~\ref{appendix:heterogeneous} for more details on the linearly varying model.

\begin{figure}[htbp]
    \centering
    \includegraphics[scale=0.33]{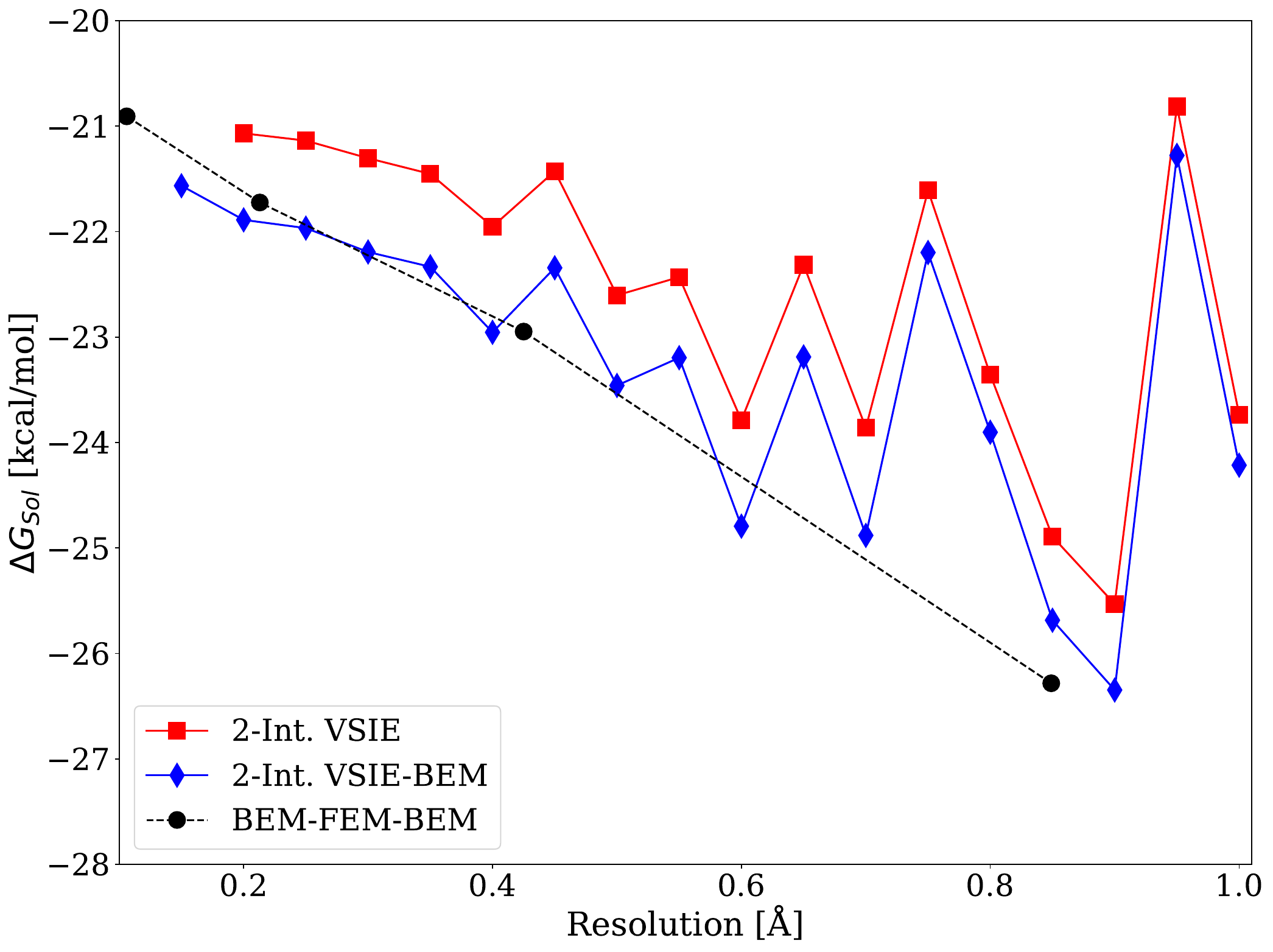}
    \caption{The solvation energy of an arginine molecule with linearly varying parameters in the intermediate layer, computed using the VSIE, VSIE-BEM, and BEM-FEM-BEM methods on refined meshes.}
    \label{fig:refvsE_Arginina2}
\end{figure}

The results presented in Figure~\ref{fig:refvsE_Arginina2} show that, unlike the case with piecewise-constant physical parameters, the solvation energies computed using the VSIE-BEM and two-interface VSIE formulations are slightly different. Importantly, both formulations converge toward the BEM-FEM-BEM result as the voxel resolution is refined. These results indicate that the methodologies remain consistent when spatially varying dielectric properties are considered.

\subsubsection{Computational Performance}

The two-interface VSIE and the VSIE-BEM formulations both model the LPBE for the layered geometry (see Figure~\ref{fig:2_Interfaces}), with possibly spatially varying parameters in the intermediate layer. While they solve the same physical system, they use different formulations for the solute domain~$\Omega_m$. That is, the two-interface VSIE calculates the electrostatic potential on a voxel mesh inside $\Omega_m$. In contrast, the VSIE-BEM formulation does not mesh $\Omega_m$ but uses a BEM formulation at $\Gamma_m$ to represent the electrostatic potential. This modeling difference results in different linear systems (compare Eq.~\eqref{eq:weakform_twointerfaces} with \eqref{eq:weakform_vsiebem}) and, therefore, different memory requirements and GMRES convergence behavior. Let us analyze the computational performance of these two formulations on the same arginine model as in Section~\ref{sec:results:arginine:constant}, which uses piecewise-constant physical parameters.

\begin{table}[htbp]
    \centering
    \caption{The computational performance of the two-interface VSIE and the VSIE-BEM formulations for the arginine model with piecewise-constant physical parameters at different voxel resolutions. The reported statistics are: mesh resolution (res) in \AA, degrees of freedom (DoFs), GMRES iterations (iter), and the measured memory usage (mem) in GByte.}
    \label{table:Comparacion_VSIEBEM}
    \begin{tabular}{|c|c|c|c|c|c|c|}
        \hline
        \textbf{Res.} & \multicolumn{3}{c|}{\textbf{two-interface VSIE}}  & \multicolumn{3}{c|}{\textbf{VSIE-BEM}} \\ 
        \cline{2-7}
        & \textbf{DoFs} & \textbf{Iter.} & \textbf{Mem.} \textbf{[Gb]} & \textbf{DoFs} & \textbf{Iter.} & \textbf{Mem.} \textbf{[Gb]} \\ 
        \hline
        1.000 & 2,010 & 18 & 2.2 & 2,113 & 77 & 2.2 \\
        0.750 & 4,134 & 20 & 2.3 & 4,184 & 87 & 2.3 \\
        0.500 & 11,865 & 23 & 3.3 & 11,383 & 101	& 3.2 \\
        0.375 & 25,615 & 25 & 7.5 & 23,723 & 113	& 6.4 \\
        0.250 & 78,069 & 29 & 51.3 & 69,122 & 135 & 38.3 \\
        \hline
    \end{tabular}
\end{table}

The results presented in Table~\ref{table:Comparacion_VSIEBEM} show the influence of the different meshing strategies between the two-interface VSIE and VSIE-BEM (see Figure~\ref{fig:mesh:arginine}) on the size of the linear system and the memory requirements. Precisely, the VSIE-BEM does not require voxels in the solute domain~$\Omega_m$ but uses two sets of DoFs at the dielectric interface~$\Gamma_m$. The benefits of avoiding the volumetric grid, at the expense of another surface grid, are especially visible at finer meshes. For example, at the finest mesh of 0.25~\AA, the VSIE-BEM requires only 38.3~GB, compared to 51.3~GB for the two-interface VSIE formulation, representing a significant saving in memory consumption.

The results also show that the two-interface VSIE yields faster GMRES convergence across all benchmarks than the VSIE-BEM formulation. While a full analysis of convergence behavior is outside the scope of this manuscript, we emphasize the favorable structure of the VSIE system~\eqref{eq:weakform_twointerfaces}. Precisely, the blocks on the main diagonal all include a mass matrix. Computational studies for coupled BEM have shown that such a structure benefits the accumulation of eigenvalues and the conditioning of the linear system~\cite{search2022towards}, which is expected to carry over to the VSIE system. In contrast, this property is not present in the VSIE-BEM system~\eqref{eq:weakform_vsiebem} due to the inclusion of the BEM equation. Consequently, improving the conditioning of the VSIE-BEM system constitutes an important direction for future work, for example, through the design of an efficient preconditioner or a different coupling strategy between the VSIE and BEM.

\subsubsection{Large-Scale Realistic Geometries}

As the mesh convergence studies of the VSIE formulations on the spherical and arginine models were successful, let us consider larger molecular systems. Specifically, we use the proteins 1PGB, 1BPI and 1LYZ, which contain 855, 892 and 1960 atoms, respectively, as well as the nucleic acid structures 1AJF and 1RNA, which contain 581 and 881 atoms, respectively. For all molecules, the physical parameters are set to $\epsilon_i=20$[-] and an inverse Debye length of $\kappa_i=0.06$[\AA${}^{-1}$]. We select a voxel resolution of $0.5$~[\AA] because literature on finite-difference methods confirms that it provides accurate estimates of the solvation energy \cite{sorensen2014comprehensive}. Furthermore, the above benchmarks show that the VSIE formulation converges to the reference values at this mesh size. For example, in the arginine example with constant physical parameters, Fig.~\ref{fig:refvsE_Arginina1} shows that both VSIE formulations yield a solvation energy of $-22.819$~[kcal/mol] for a voxel resolution of $0.5$~\AA. The relative difference with respect to the BEM-FEM-BEM approach, computed using a fine mesh with a resolution of $0.125$~\AA, is $7.66\%$. Table~\ref{table:Energia_Moleculas_Grandes_Realistas} presents the solvation energy and system sizes for the different molecules, calculated with the two-interface VSIE and VSIE-BEM formulations. We also included results with the BEM-BEM-BEM formulation for the piecewise-constant model.

\begin{table}[htbp]
    \centering
    \caption{The solvation energy in [kcal/mol] calculated for different molecules using constant and linear dielectric profiles in the intermediate layer. The two-interface VSIE and VSIE-BEM formulations were performed at a voxel resolution of 0.5~[\AA]. The BEM formulation uses a triangular surface mesh with a characteristic length of 0.5~[\AA] to provide reference values for the piecewise-constant model. The number of degrees of freedom (DoFs) equals the size of the linear system.}
    \label{table:Energia_Moleculas_Grandes_Realistas}
    \footnotesize
    \renewcommand{\arraystretch}{1.5}
    \begin{tabular}{|c|c|c|c|c|c|c|c|}
        \hline
        \multirow{2}{*}{\textbf{Molecule}} & \multicolumn{3}{c|}{\textbf{two-interface VSIE}} & \multicolumn{3}{c|}{\textbf{VSIE-BEM}} & \multirow{2}{*}{\shortstack{\textbf{BEM} \\ \textbf{[kcal/mol]}}} \\
        \cline{2-7}
        & \textbf{DoFs}  & \shortstack{\textbf{Constant} \\ \textbf{[kcal/mol]}} & \shortstack{\textbf{Linear} \\ \textbf{[kcal/mol]}} & \textbf{DoFs}  &  \shortstack{\textbf{Constant} \\ \textbf{[kcal/mol]}} &
        \shortstack{\textbf{Linear} \\ \textbf{[kcal/mol]}} & \\
        \hline
        1PGB & 171,023  & -212.55   & -193.07  & 126,793 & -212.50   & -202.40  & -207.90 \\
        1BPI & 179,492  &  -330.90  & -295.52  & 140,189 & -330.84   & -308.63  & -327.79 \\
        1LYZ & 321,057  & -509.98   & -424.10  & 223,178 & -509.78   & -445.09  & -500.08 \\
        1AJF & 149,272  & -1054.07  & -1035.94 & 122,900 &  -1053.75 & -1048.31 & -1051.32 \\
        1RNA & 222,609  &  -2017.77 & -1937.77 & 179,689 & -2016.55  & -1957.96 & -2005.94 \\
        \hline
    \end{tabular}
\end{table}

The number of DoFs for the two-interface VSIE and VSIE-BEM formulations scale differently with molecule size. As shown in Table~\ref{table:Energia_Moleculas_Grandes_Realistas}, there is a significant reduction in DoFs for the VSIE-BEM compared to the two-interface VSIE. This improvement is especially evident at larger molecules, where the solute domain has a higher volume-to-surface ratio. This has a direct impact on memory, which scales quadratically with the number of DoFs for dense matrices. Hence, the VSIE-BEM formulation is particularly well-suited to larger biomolecular systems.

When analyzing the solvation energies for the piecewise-constant parameter model, we immediately notice the strong coherence between the two-interface VSIE and VSIE-BEM formulations. The relative difference remains below 0.06\%. Furthermore, they are also close to the reference values calculated with the BEM-BEM-BEM formulation, confirming the consistency of the computational approaches. When comparing the two VSIE variants for the piecewise-linear model, the differences are slightly higher but remain below 4.95\%, confirming the accuracy of the proposed VSIE formulations.

Using piecewise-constant and piecewise-linear parameters are two different approaches to model the first hydration layers between the solute and solvent domains. The first uses constant values for the permittivity and inverse Debye length in $\Omega_i$, while the second uses linearly varying parameters in the intermediate layer. Since these are two different approaches to model the physics, the solvation energy is expected to differ as well. Indeed, the results in Table~\ref{table:Energia_Moleculas_Grandes_Realistas} show that the solvation energy is smaller when using a linear model in the intermediate layer compared to the constant model. This is expected, as the dielectric response in the linearly varying permittivity region is smaller than the case where $\epsilon_i=80$ throughout, yielding lower polarization and hence solvation free energy.

\begin{figure}[htbp]
      \centering
      \begin{subfigure}{0.48\textwidth}
          \centering
          \includegraphics[width=\textwidth]{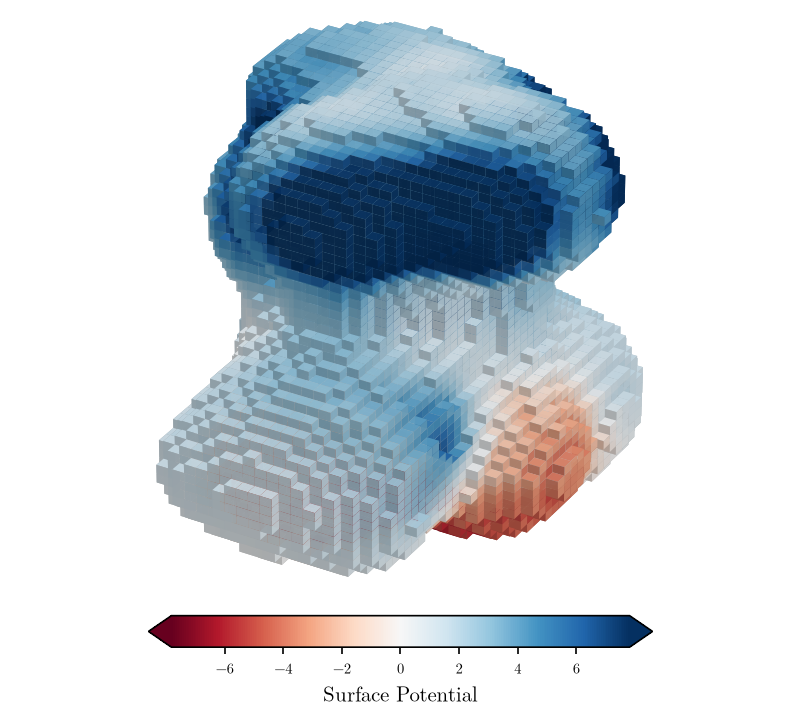}
          \caption{Arginine}
      \end{subfigure}
      \hfill
      \begin{subfigure}{0.48\textwidth}
          \centering
          \includegraphics[width=\textwidth]{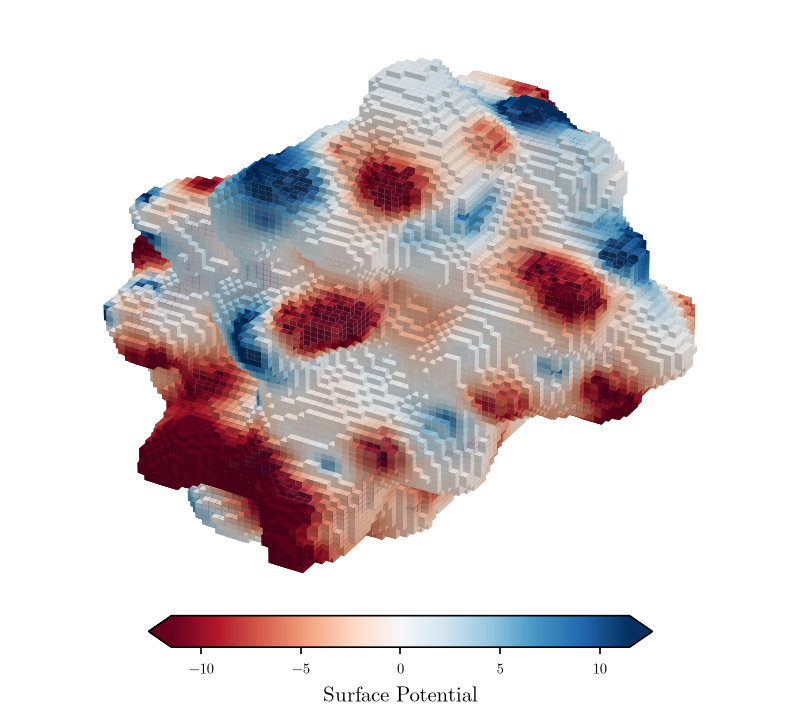}
          \caption{1PGB}
      \end{subfigure}
      \vspace{0.5em} 
      \begin{subfigure}{0.48\textwidth}
          \centering
          \includegraphics[width=\textwidth]{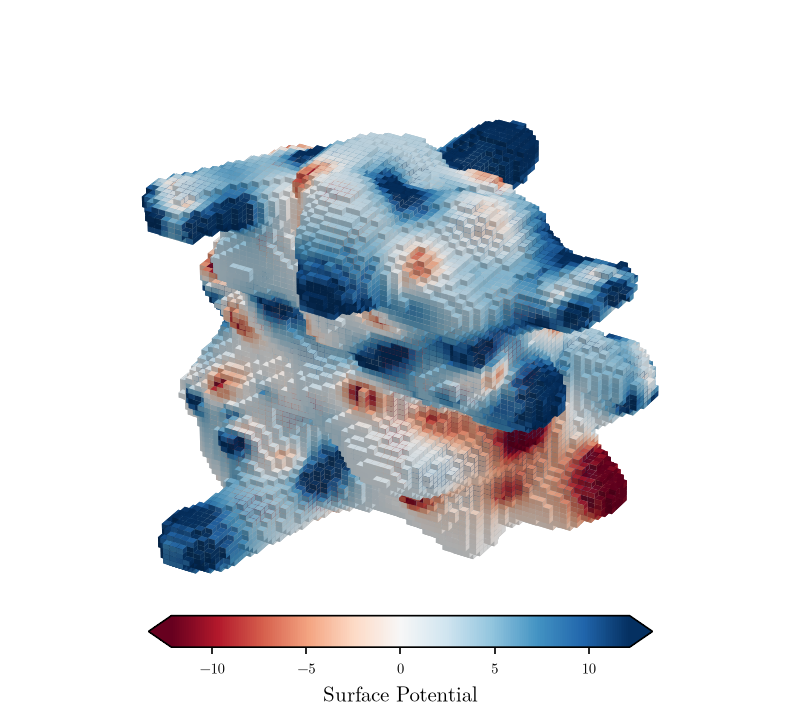}
          \caption{1BPI}
      \end{subfigure}
      \hfill
      \begin{subfigure}{0.48\textwidth}
          \centering
          \includegraphics[width=\textwidth]{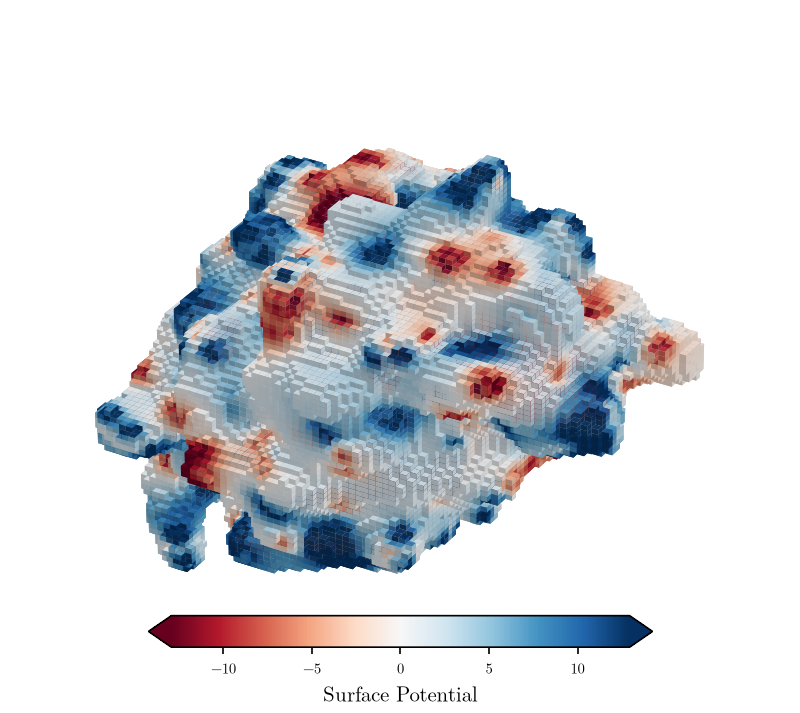}
          \caption{1LYZ}
      \end{subfigure}
      \vspace{0.5em}
      \begin{subfigure}{0.48\textwidth}
          \centering
          \includegraphics[width=\textwidth]{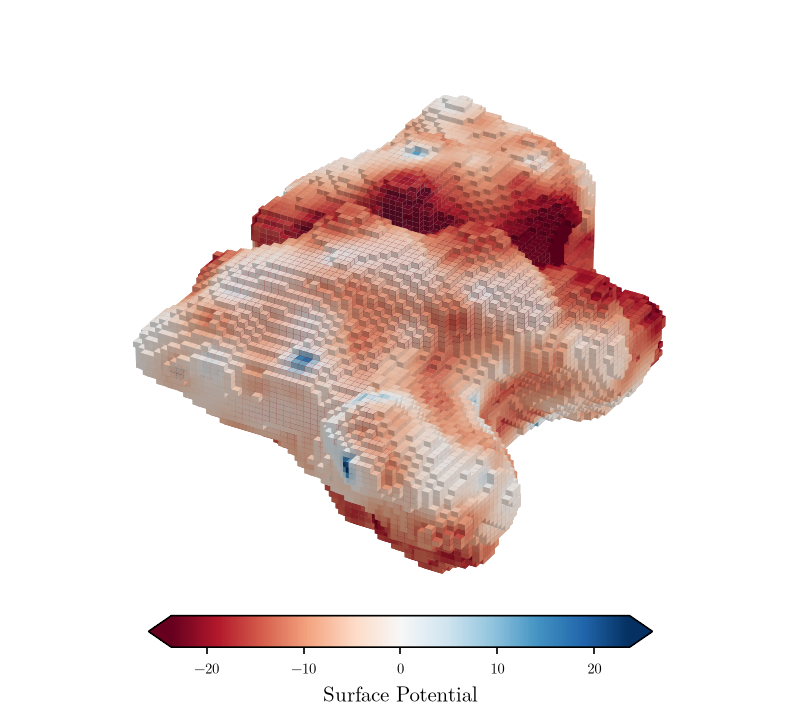}
          \caption{1AJF}
      \end{subfigure}
      \hfill
      \begin{subfigure}{0.48\textwidth}
          \centering
          \includegraphics[width=\textwidth]{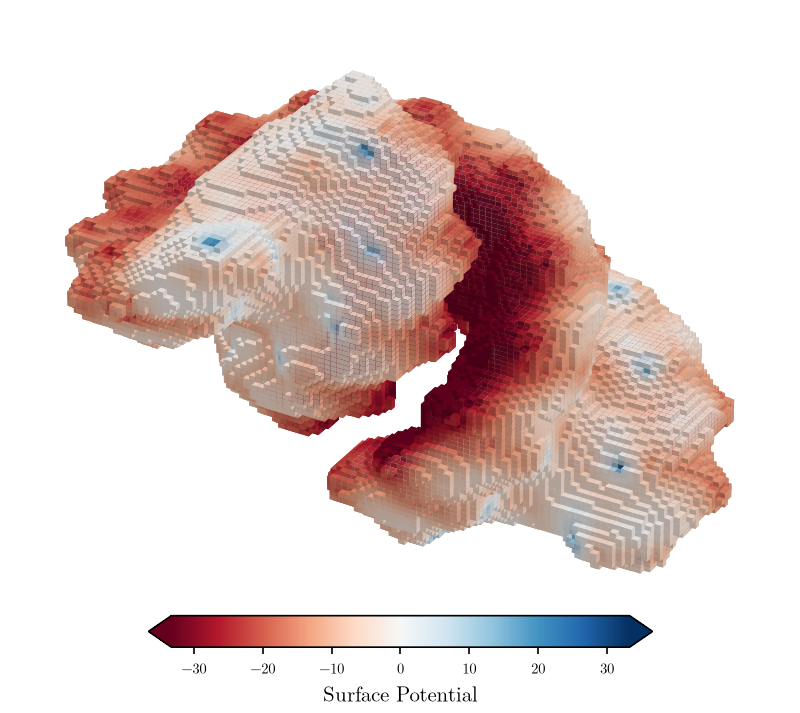}
          \caption{1RNA}
      \end{subfigure}
      \caption{The nondimensional electrostatic potential on the surface of the solute $\Gamma_m$, calculated with the VSIE-BEM formulation for piecewise-constant parameters.}
      \label{fig:dirichlet_trace}
\end{figure}

Finally, Fig.~\ref{fig:dirichlet_trace} illustrates the computed surface electrostatic potential for the analyzed molecules with the VSIE-BEM approach for constant parameters. Although the discretization results in a staircase representation of the molecular surface, these visualizations provide useful insight into the distribution of the electrostatic potential, which is valuable input in applications like drug design. Moreover, the interpolation of the surface potential from a Cartesian-type mesh to the exact location of the SES is challenging. A simple trilinear interpolation can introduce important errors to the surface electrostatic potential, and usually more elaborate methods are required, like least-squares reconstruction~\cite{harris2017numerical}.

\section{Conclusions}

This work introduced a novel numerical method for solving the linearized Poisson-Boltzmann equation in molecular electrostatics by coupling volume and surface integral equations. The volume integrals can represent problems with heterogeneous physical properties, while the surface integrals provide an efficient description of an infinite domain and parameter jumps at interfaces. Moreover, we coupled the VSIE with a BEM formulation within the solute region, thereby providing accurate representations of point charges and further reducing memory requirements for large-scale molecular systems.

We verified our implementation of the VSIE formulations by comparing the calculated solvation energy with those from other numerical solvers. We performed mesh convergence studies on canonical geometries, such as the Kirkwood sphere, and on small molecular structures, such as arginine. The numerical results also demonstrate that the proposed methods can be used to model realistic biomolecules at full-protein scales. In particular, the VSIE–BEM coupling reduces memory consumption compared to the VSIE formulation, owing to the BEM's reduced volumetric discretization, which becomes more pronounced as the molecule size increases.

This manuscript confirmed the accuracy and consistency of the VSIE methodology for solving the LPBE in molecular electrostatics through computational verification. Our future work will focus on the efficiency of the numerical methods so that much larger molecules can be simulated. One possible direction is to develop preconditioning strategies and investigate alternative integral-equation formulations that improve the GMRES convergence. In addition, memory consumption and algorithmic scaling currently limit calculations for larger molecules and finer mesh resolutions. The computational complexity can still be significantly improved by developing fast solvers based on the Fast Multipole Method \cite{LuETal2006, wang2021high} or hierarchical matrix compression \cite{borm2010efficient, almuna2026robust} that reduce the computational requirements for evaluating long-range interactions.

\section*{Data and software availability}
The Python code and input files used for the computational experiments are available on GitHub: \url{https://github.com/MauricioGM95/VSIE_PBE}.

\section*{Acknowledgment}
This work was financially supported by the Agencia Nacional de Investigación y Desarrollo (ANID), Chile. AAM acknowledges the support of DOCTORADO BECAS CHILE 72250237 [ANID]. MGM thanks the support from BECAS DOCTORADO NACIONAL 21263334 [ANID] and Universidad Técnica Federico Santa María through Programa de Iniciación a la Investigación Científica (PIIC). CDC acknowledges the support of FONDECYT Regular 1261879 and ANID CCTVal CIA2500027 [ANID]. EW acknowledges the support of FONDECYT 1230642 [ANID].

\printbibliography

@incollection{sorensen2014comprehensive,
  title={A Comprehensive Exploration of Physical and Numerical Parameters in the Poisson--Boltzmann Equation for Applications to Receptor--Ligand Binding: A Practical Guide to PB},
  author={S{\o}rensen, Jesper and Fenley, Marcia O and Amaro, Rommie E},
  booktitle={Computational Electrostatics for Biological Applications: Geometric and Numerical Approaches to the Description of Electrostatic Interaction Between Macromolecules},
  pages={39--71},
  year={2014},
  publisher={Springer}
}

@article{boschitsch2002fast,
  title={Fast boundary element method for the linear Poisson- Boltzmann equation},
  author={Boschitsch, Alexander H and Fenley, Marcia O and Zhou, Huan-Xiang},
  journal={The Journal of Physical Chemistry B},
  volume={106},
  number={10},
  pages={2741--2754},
  year={2002},
  publisher={ACS Publications}
}

@article{altman2009accurate,
  title={Accurate solution of multi-region continuum biomolecule electrostatic problems using the linearized Poisson--Boltzmann equation with curved boundary elements},
  author={Altman, Michael D and Bardhan, Jaydeep P and White, Jacob K and Tidor, Bruce},
  journal={Journal of Computational Chemistry},
  volume={30},
  number={1},
  pages={132--153},
  year={2009},
  publisher={Wiley Online Library}
}

@article{GilsonETal1985,
    Author = {M. K. Gilson and A. Rashin and R. Fine and B. Honig},
    Journal = {Journal of Molecular Biology},
    Pages = {503--516},
    Title = {On the Calculation of Electrostatic Interactions in Proteins},
    Volume = {184},
    Year = {1985}}

@article{rocchia2001extending,
  title={Extending the applicability of the nonlinear Poisson-Boltzmann equation: multiple dielectric constants and multivalent ions},
  author={Rocchia, Walter and Alexov, Emil and Honig, Barry},
  journal={The Journal of Physical Chemistry B},
  volume={105},
  number={28},
  pages={6507--6514},
  year={2001},
  publisher={ACS Publications}
}

@article{boschitsch2011fast,
  title={A fast and robust Poisson--Boltzmann solver based on adaptive Cartesian grids},
  author={Boschitsch, Alexander H and Fenley, Marcia O},
  journal={Journal of Chemical Theory and Computation},
  volume={7},
  number={5},
  pages={1524--1540},
  year={2011},
  publisher={ACS Publications}
}

@article{JurrusETal2018,
  title={Improvements to the APBS biomolecular solvation software suite},
  author={Jurrus, Elizabeth and Engel, Dave and Star, Keith and Monson, Kyle and Brandi, Juan and Felberg, Lisa E and Brookes, David H and Wilson, Leighton and Chen, Jiahui and Liles, Karina and others},
  journal={Protein Science},
  volume={27},
  number={1},
  pages={112--128},
  year={2018},
  publisher={Wiley Online Library}
}

@article{cortis1997numerical,
  title={Numerical solution of the Poisson--Boltzmann equation using tetrahedral finite-element meshes},
  author={Cortis, Christian M and Friesner, Richard A},
  journal={Journal of Computational Chemistry},
  volume={18},
  number={13},
  pages={1591--1608},
  year={1997},
  publisher={Wiley Online Library}
}

@article{shaw1985theory,
  title={Theory of the Poisson Green’s function for discontinuous dielectric media with an application to protein biophysics},
  author={Shaw, PB},
  journal={Physical Review A},
  volume={32},
  number={4},
  pages={2476},
  year={1985},
  publisher={APS}
}

@article{yoon1990boundary,
  title={A boundary element method for molecular electrostatics with electrolyte effects},
  author={Yoon, Byung Jun and Lenhoff, AM},
  journal={Journal of Computational Chemistry},
  volume={11},
  number={9},
  pages={1080--1086},
  year={1990},
  publisher={Wiley Online Library}
}

@article{cooper2014biomolecular,
  title={A biomolecular electrostatics solver using Python, GPUs and boundary elements that can handle solvent-filled cavities and Stern layers},
  author={Cooper, Christopher D and Bardhan, Jaydeep P and Barba, Lorena A},
  journal={Computer physics communications},
  volume={185},
  number={3},
  pages={720--729},
  year={2014},
  publisher={Elsevier}
}

@article{geng2013treecode,
  title={A treecode-accelerated boundary integral Poisson--Boltzmann solver for electrostatics of solvated biomolecules},
  author={Geng, Weihua and Krasny, Robert},
  journal={Journal of Computational Physics},
  volume={247},
  pages={62--78},
  year={2013},
  publisher={Elsevier}
}

@article{bond2010first,
  title={A first-order system least-squares finite element method for the Poisson-Boltzmann equation},
  author={Bond, Stephen D and Chaudhry, Jehanzeb Hameed and Cyr, Eric C and Olson, Luke N},
  journal={Journal of Computational Chemistry},
  volume={31},
  number={8},
  pages={1625--1635},
  year={2010},
  publisher={Wiley Online Library}
}

@article{chen2007finite,
  title={The finite element approximation of the nonlinear Poisson--Boltzmann equation},
  author={Chen, Long and Holst, Michael J and Xu, Jinchao},
  journal={SIAM journal on numerical analysis},
  volume={45},
  number={6},
  pages={2298--2320},
  year={2007},
  publisher={SIAM}
}

@article{xie2007new,
  title={A new minimization protocol for solving nonlinear Poisson--Boltzmann mortar finite element equation},
  author={Xie, Dexuan and Zhou, Shuzi},
  journal={BIT Numerical Mathematics},
  volume={47},
  number={4},
  pages={853--871},
  year={2007},
  publisher={Springer}
}

@article{BakerETal2001,
    Author = {N. A. Baker and D. Sept and M. J. Holst and J. A. Mc{C}ammon},
    Journal = {Proceedings of the National Academy of Sciences of the USA},
    Pages = {10037--10041},
    Title = {Electrostatics of Nanoysystems: Application to microtubules and the ribosome},
    Volume = {98},
    Year = {2001}}

@article{juffer1991electric,
  title={The electric potential of a macromolecule in a solvent: A fundamental approach},
  author={Juffer, Andr{\'e}H and Botta, Eugen FF and van Keulen, Bert AM and van der Ploeg, Auke and Berendsen, Herman JC},
  journal={Journal of Computational Physics},
  volume={97},
  number={1},
  pages={144--171},
  year={1991},
  publisher={Elsevier}
}

@article{LuETal2006,
	Author = {Lu, B. and Cheng, X. and Huang, J. and McCammon, J. A.},
	Journal = {Proceedings of the National Academy of Sciences of the USA},
	Number = {51},
	Pages = {19314--19319},
	Title = {Order {$N$} algorithm for computation of electrostatic interactions in biomolecular systems},
	Volume = {103},
	Year = {2006},
}

@article{search2022towards,
	title={Towards optimal boundary integral formulations of the {P}oisson-{B}oltzmann equation for molecular electrostatics},
	author={Search, Stefan D and Cooper, Christopher D and van~'t~Wout, Elwin},
	journal={Journal of Computational Chemistry},
	volume={43},
	number={10},
	pages={674--691},
	year={2022},
	publisher={Wiley Online Library},
	doi={10.1002/jcc.26825}
}

@article{felberg2017pb,
  title={PB-AM: An open-source, fully analytical linear Poisson-Boltzmann solver},
  author={Felberg, Lisa E and Brookes, David H and Yap, Eng-Hui and Jurrus, Elizabeth and Baker, Nathan A and Head-Gordon, Teresa},
  journal={Journal of computational chemistry},
  volume={38},
  number={15},
  pages={1275--1282},
  year={2017},
  publisher={Wiley Online Library}
}

@article{siryk2022arbitrary,
  title={Arbitrary-Shape Dielectric Particles Interacting in the Linearized Poisson--Boltzmann Framework: An Analytical Treatment},
  author={Siryk, Sergii V and Rocchia, Walter},
  journal={The Journal of Physical Chemistry B},
  volume={126},
  number={49},
  pages={10400--10426},
  year={2022},
  publisher={ACS Publications}
}

@article{jha2023linear,
  title={Linear scaling computation of forces for the domain-decomposition linear Poisson--Boltzmann method},
  author={Jha, Abhinav and Nottoli, Michele and Mikhalev, Aleksandr and Quan, Chaoyu and Stamm, Benjamin},
  journal={The Journal of Chemical Physics},
  volume={158},
  number={10},
  year={2023},
  publisher={AIP Publishing}
}

@article{jha2023domain,
  title={Domain decomposition method for Poisson--Boltzmann equations based on Solvent Excluded Surface},
  author={Jha, Abhinav and Stamm, Benjamin},
  journal={arXiv preprint arXiv:2309.06862},
  year={2023}
}

@article{boschitsch2004hybrid,
  title={Hybrid boundary element and finite difference method for solving the nonlinear Poisson--Boltzmann equation},
  author={Boschitsch, Alexander H and Fenley, Marcia O},
  journal={Journal of Computational Chemistry},
  volume={25},
  number={7},
  pages={935--955},
  year={2004},
  publisher={Wiley Online Library}
}

@article{ying2018hybrid,
  title={A hybrid solver of size modified Poisson--Boltzmann equation by domain decomposition, finite element, and finite difference},
  author={Ying, Jinyong and Xie, Dexuan},
  journal={Applied Mathematical Modelling},
  volume={58},
  pages={166--180},
  year={2018},
  publisher={Elsevier}
}

@article{bsbbbc2023coupling,
author = {Bosy, Micha{\l} and Scroggs, Matthew W. and Betcke, Timo and Burman, Erik and Cooper, Christopher D.},
title = {Coupling finite and boundary element methods to solve the Poisson-Boltzmann equation for electrostatics in molecular solvation},
journal = {Journal of Computational Chemistry},
volume = {45},
number = {11},
pages = {787-797},
year = {2024}
}

@article{hage1991scattering,
  title={Scattering from arbitrarily shaped particles: theory and experiment},
  author={Hage, Joniek I and Greenberg, J Mayo and Wang, Ru T},
  journal={Applied Optics},
  volume={30},
  number={9},
  pages={1141--1152},
  year={1991},
  publisher={Optical Society of America}
}

@article{van2008well,
  title={Well-posedness of domain integral equations for a dielectric object in homogeneous background},
  author={Van Beurden, MC and Van Eijndhoven, SJL},
  journal={Journal of Engineering Mathematics},
  volume={62},
  number={3},
  pages={289--302},
  year={2008},
  publisher={Springer}
}

@article{costabel2012essential,
  title={The essential spectrum of the volume integral operator in electromagnetic scattering by a homogeneous body},
  author={Costabel, Martin and Darrigrand, Eric and Sakly, Hamdi},
  journal={Comptes Rendus. Math{\'e}matique},
  volume={350},
  number={3-4},
  pages={193--197},
  year={2012}
}

@article{draine1994discrete,
  title={Discrete-dipole approximation for scattering calculations},
  author={Draine, Bruce T and Flatau, Piotr J},
  journal={Journal of the Optical Society of America A},
  volume={11},
  number={4},
  pages={1491--1499},
  year={1994},
  publisher={Optical Society of America}
}

@article{yurkin2007discrete,
  title={The discrete dipole approximation: an overview and recent developments},
  author={Yurkin, Maxim A and Hoekstra, Alfons G},
  journal={Journal of Quantitative Spectroscopy and Radiative Transfer},
  volume={106},
  number={1-3},
  pages={558--589},
  year={2007},
  publisher={Elsevier}
}

@article{schaubert1984tetrahedral,
  title={A tetrahedral modeling method for electromagnetic scattering by arbitrarily shaped inhomogeneous dielectric bodies},
  author={Schaubert, DHDR and Wilton, D and Glisson, A},
  journal={IEEE Transactions on Antennas and Propagation},
  volume={32},
  number={1},
  pages={77--85},
  year={1984},
  publisher={IEEE}
}

@article{lu2000coupled,
  title={A coupled surface-volume integral equation approach for the calculation of electromagnetic scattering from composite metallic and material targets},
  author={Lu, Cai-Cheng and Chew, Weng Cho},
  journal={IEEE Transactions on Antennas and Propagation},
  volume={48},
  number={12},
  pages={1866--1868},
  year={2000},
  publisher={IEEE}
}

@article{shen1995calculation,
  title={Calculation of binding energy differences for receptor--ligand systems using the Poisson-Boltzmann method},
  author={Shen, Jian and Quiocho, Florante A},
  journal={Journal of Computational Chemistry},
  volume={16},
  number={4},
  pages={445--448},
  year={1995},
  publisher={Wiley Online Library}
}

@article{Baker2004,
	Author = {N. A. Baker},
	Journal = {Methods in Enzymology},
	Pages = {94--118},
	Title = {{Poisson--Boltzmann} methods for biomolecular electrostatics},
	Volume = {383},
	Year = {2004}}

@article{roux1999implicit,
  title={Implicit solvent models},
  author={Roux, Beno{\i}t and Simonson, Thomas},
  journal={Biophysical chemistry},
  volume={78},
  number={1-2},
  pages={1--20},
  year={1999},
  publisher={Elsevier}
}

@article{decherchi2015implicit,
  title={Implicit solvent methods for free energy estimation},
  author={Decherchi, Sergio and Masetti, Matteo and Vyalov, Ivan and Rocchia, Walter},
  journal={European journal of medicinal chemistry},
  volume={91},
  pages={27--42},
  year={2015},
  publisher={Elsevier}
}

@article{fogolari1999biomolecular,
  title={Biomolecular electrostatics with the linearized Poisson-Boltzmann equation},
  author={Fogolari, Federico and Zuccato, Pierfrancesco and Esposito, Gennaro and Viglino, Paolo},
  journal={Biophysical journal},
  volume={76},
  number={1},
  pages={1--16},
  year={1999},
  publisher={Elsevier}
}

@article{aballay2026nested,
  title={Nested Volume-Surface Integral Equations for Acoustics},
  author={Aballay, Danilo and van~'t~Wout, Elwin},
  journal={arXiv preprint arXiv:2607.06429},
  year={2026}
}

@article{costabel2015spectrum,
  title={On the spectrum of volume integral operators in acoustic scattering},
  author={Costabel, Martin},
  journal={Integral methods in science and engineering},
  pages={119--127},
  year={2015},
  publisher={Springer}
}

@article{LH24,
	title = {Volume Integral Equations and Single-Trace Formulations for Acoustic Wave Scattering in an Inhomogeneous Medium},
	author = {Ignacio Labarca and Ralf Hiptmair},
	journal = {Computational Methods in Applied Mathematics},
    volume={24},
	number={1},
	pages={119--139},
	year={2024},
	publisher={De Gruyter}
}

@phdthesis{L24,
	title={Coupled {B}oundary-{V}olume {I}ntegral {E}quations for {W}ave {P}ropagation},
	author={Labarca-Figueroa, Ignacio},
	year={2024},
	school={ETH Zurich}
}

@article{LH25,
  title={Coupled boundary and volume integral equations for electromagnetic scattering},
  author={Labarca-Figueroa, Ignacio and Hiptmair, Ralf},
  journal={Journal of Computational and Applied Mathematics},
  volume={461},
  pages={116443},
  year={2025},
  publisher={Elsevier}
}

@article{guerrero2025some,
  title={Some Challenges of Diffused Interfaces in Implicit-Solvent Models},
  author={Guerrero-Montero, Mauricio and Bosy, Micha{\l} and Cooper, Christopher D},
  journal={Journal of Computational Chemistry},
  volume={46},
  number={3},
  pages={e70036},
  year={2025},
  publisher={Wiley Online Library}
}

@book{duffy2015green,
  title={Green's functions with applications},
  author={Duffy, Dean G},
  year={2015},
  publisher={CRC Press},
  address={Boca Raton, FL},
  isbn={978-1-4822-5102-9}
}

@book{steinbach2008numerical,
	title={Numerical approximation methods for elliptic boundary value problems: finite and boundary elements},
	author={Steinbach, Olaf},
	year={2008},
	publisher={Springer},
	address={New York},
	doi={10.1007/978-0-387-68805-3}
}

@book{sauter2010boundary,
  title={Boundary Element Methods},
  author={Sauter, S.A. and Schwab, C.},
  isbn={9783540680932},
  series={Springer Series in Computational Mathematics},
  year={2010},
  publisher={Springer Berlin Heidelberg}
}

@article{wang2021high,
  title={High-productivity, high-performance workflow for virus-scale electrostatic simulations with Bempp-Exafmm},
  author={Wang, Tingyu and Cooper, Christopher D and Betcke, Timo and Barba, Lorena A},
  journal={arXiv preprint arXiv:2103.01048},
  year={2021}
}

@article{pal2004anomalous,
  title={Anomalous dielectric relaxation of water molecules at the surface of an aqueous micelle},
  author={Pal, Subrata and Balasubramanian, Sundaram and Bagchi, Biman},
  journal={The Journal of chemical physics},
  volume={120},
  number={4},
  pages={1912--1920},
  year={2004},
  publisher={American Institute of Physics}
}

@article{sterpone2012magnitude,
  title={Magnitude and molecular origin of water slowdown next to a protein},
  author={Sterpone, Fabio and Stirnemann, Guillaume and Laage, Damien},
  journal={Journal of the American Chemical Society},
  volume={134},
  number={9},
  pages={4116--4119},
  year={2012},
  publisher={ACS Publications}
}

@article{li2013dielectric,
  title={On the dielectric “constant” of proteins: smooth dielectric function for macromolecular modeling and its implementation in DelPhi},
  author={Li, Lin and Li, Chuan and Zhang, Zhe and Alexov, Emil},
  journal={Journal of Chemical Theory and Computation},
  volume={9},
  number={4},
  pages={2126--2136},
  year={2013},
  publisher={ACS Publications}
}

@article{fumagalli2018anomalously,
  title={Anomalously low dielectric constant of confined water},
  author={Fumagalli, Laura and Esfandiar, Ali and Fabregas, Rene and Hu, Sheng and Ares, Pablo and Janardanan, Amritha and Yang, Qian and Radha, Boya and Taniguchi, Takashi and Watanabe, Kenji and others},
  journal={Science},
  volume={360},
  number={6395},
  pages={1339--1342},
  year={2018},
  publisher={American Association for the Advancement of Science}
}

@article{groth2021accelerating,
	title={Accelerating frequency-domain numerical methods for weakly nonlinear focused ultrasound using nested meshes},
	author={Groth, Samuel P and G{\'e}lat, Pierre and Haqshenas, Seyyed R and Saffari, Nader and van~'t~Wout, Elwin and Betcke, Timo and Wells, Garth N},
	journal={The Journal of the Acoustical Society of America},
	volume={150},
	number={1},
	pages={441--453},
	year={2021},
	publisher={Acoustical Society of America},
	doi={10.1121/10.0005655}
}

@book{borm2010efficient,
	title={Efficient numerical methods for non-local operators: H2-matrix compression, algorithms and analysis},
	author={B{\"o}rm, Steffen},
	volume={14},
	series={EMS Tracts in Mathematics},
	year={2010},
	publisher={European Mathematical Society},
	address={Z{\"u}rich},
	doi={10.4171/091}
}

@article{almuna2026robust,
	title={Robust Hierarchical Matrix Compression of Acoustic Volume and Boundary Integral Operators},
	author={Almuna-Morales, Alberto and Aballay, Danilo and Labarca-Figueroa, Ignacio and van~'t~Wout, Elwin},
	journal={arXiv preprint arXiv:2607.19500},
	year={2026},
	doi={10.48550/arXiv.2607.19500}
}

@article{connolly1983analytical,
  title={Analytical molecular surface calculation},
  author={Connolly, Michael L},
  journal={Journal of applied crystallography},
  volume={16},
  number={5},
  pages={548--558},
  year={1983},
  publisher={International Union of Crystallography}
}

@article{kirkwood1934theory,
  title={Theory of solutions of molecules containing widely separated charges with special application to zwitterions},
  author={Kirkwood, John G},
  journal={The Journal of Chemical Physics},
  volume={2},
  number={7},
  pages={351--361},
  year={1934},
  publisher={American Institute of Physics}
}

@article{almuna2026full,
	title={Full-wave modeling of transcranial ultrasound using volume-surface integral equations and {CT}-derived heterogeneous skull data},
	author={Almuna-Morales, Alberto and Aballay, Danilo and G{\'e}lat, Pierre and Haqshenas, Reza and van~'t~Wout, Elwin},
	journal={Ultrasonics},
	volume={161},
	pages={107954},
	year={2026},
	month={5},
	publisher={Elsevier},
	doi={10.1016/j.ultras.2026.107954}
}

@article{decherchi2013general,
  title={A general and robust ray-casting-based algorithm for triangulating surfaces at the nanoscale},
  author={Decherchi, Sergio and Rocchia, Walter},
  journal={PloS one},
  volume={8},
  number={4},
  pages={e59744},
  year={2013},
  publisher={Public Library of Science, San Francisco, USA}
}

@article{wout2022fembem,
	title={Stable and efficient {FEM}-{BEM} coupling with {OSRC} regularisation for acoustic wave transmission},
	author={van~'t~Wout, Elwin},
	journal={Journal of Computational Physics},
	volume={450},
	pages={110867},
	year={2022},
	publisher={Elsevier},
	doi={10.1016/j.jcp.2021.110867}
}

@article{bleszynski2008fast,
	title={Fast volumetric integral-equation solver for acoustic wave propagation through inhomogeneous media},
	author={Bleszynski, E and Bleszynski, M and Jaroszewicz, T},
	journal={The Journal of the Acoustical Society of America},
	volume={124},
	number={1},
	pages={396--408},
	year={2008},
	publisher={Acoustical Society of America},
	doi={10.1121/1.2924203}
}

@article{di2025nextgenpb,
  title={NextGenPB: An analytically-enabled super resolution tool for solving the Poisson-Boltzmann Equation featuring local (de) refinement},
  author={Di Florio, Vincenzo and Ansalone, Patrizio and Siryk, Sergii V and Decherchi, Sergio and De Falco, Carlo and Rocchia, Walter},
  journal={Computer Physics Communications},
  pages={109816},
  year={2025},
  publisher={Elsevier}
}

@article{gilson1988calculation,
  title={Calculation of the total electrostatic energy of a macromolecular system: solvation energies, binding energies, and conformational analysis},
  author={Gilson, Michael K and Honig, Barry},
  journal={Proteins: Structure, Function, and Bioinformatics},
  volume={4},
  number={1},
  pages={7--18},
  year={1988},
  publisher={Wiley Online Library}
}

@article{li2019delphi,
  title={DelPhi suite: new developments and review of functionalities},
  author={Li, Chuan and Jia, Zhe and Chakravorty, Arghya and Pahari, Swagata and Peng, Yunhui and Basu, Sankar and Koirala, Mahesh and Panday, Shailesh Kumar and Petukh, Marharyta and Li, Lin and others},
  journal={Journal of computational chemistry},
  volume={40},
  number={28},
  pages={2502--2508},
  year={2019},
  publisher={Wiley Online Library}
}

@article{xue2017unified,
  title={Unified construction of Green’s functions for Poisson’s equation in inhomogeneous media with diffuse interfaces},
  author={Xue, Changfeng and Deng, Shaozhong},
  journal={Journal of Computational and Applied Mathematics},
  volume={326},
  pages={296--319},
  year={2017},
  publisher={Elsevier}
}

@article{wang2021regularization,
  title={On regularization of charge singularities in solving the Poisson-Boltzmann equation with a smooth solute-solvent boundary},
  author={Wang, Siwen and Alexov, Emil and Zhao, Shan},
  journal={Mathematical biosciences and engineering: MBE},
  volume={18},
  number={2},
  pages={1370},
  year={2021}
}

@article{bonthuis2011dielectric,
  title={Dielectric profile of interfacial water and its effect on double-layer capacitance},
  author={Bonthuis, Douwe Jan and Gekle, Stephan and Netz, Roland R},
  journal={Physical review letters},
  volume={107},
  number={16},
  pages={166102},
  year={2011},
  publisher={APS}
}

@article{guerrero2026self,
  title={A Self-Adjusting FEM--BEM Coupling Scheme for the Nonlinear Poisson--Boltzmann Equation},
  author={Guerrero-Montero, Mauricio and Bosy, Micha{\l} and Cooper, Christopher D},
  journal={Computer Physics Communications},
  pages={110158},
  year={2026},
  publisher={Elsevier}
}

@article{wang2021fast,
  title={Fast multipole method for 3-D Poisson-Boltzmann equation in layered electrolyte-dielectric media},
  author={Wang, Bo and Zhang, Wenzhong and Cai, Wei},
  journal={Journal of Computational Physics},
  volume={439},
  pages={110379},
  year={2021},
  publisher={Elsevier}
}

@article{chen2011mibpb,
  title={MIBPB: a software package for electrostatic analysis},
  author={Chen, Duan and Chen, Zhan and Chen, Changjun and Geng, Weihua and Wei, Guo-Wei},
  journal={Journal of computational chemistry},
  volume={32},
  number={4},
  pages={756--770},
  year={2011},
  publisher={Wiley Online Library}
}

@article{harris2017numerical,
  title={Numerical Difficulties Computing Electrostatic Potentials Near Interfaces with the Poisson--Boltzmann Equation},
  author={Harris, Robert C and Boschitsch, Alexander H and Fenley, Marcia O},
  journal={Journal of chemical theory and computation},
  volume={13},
  number={8},
  pages={3945--3951},
  year={2017},
  publisher={ACS Publications}
}
\appendix
\appendix
\section{Heterogeneous Intermediate Layer}
\label{appendix:heterogeneous}
The layered model for the LPBE has an intermediate layer between the solute and solvent domains. The VSIE models allow spatially varying permittivity $\epsilon(\mathbf{x})$ and inverse Debye length $\kappa(\mathbf{x})$ in the intermediate layer. Specifically, as given in Eq.~\eqref{eq:Variables_2_Interfaces}, the properties are piecewise defined as
\begin{equation*}
    \begin{aligned}
        \epsilon(\mathbf{x}) &= 
        \begin{cases} 
             \epsilon_{m}, & \mathbf{x}\in\Omega_{m}; \\ 
             \epsilon_{i}(\mathbf{x}), & \mathbf{x}\in\Omega_{i}; \\ 
             \epsilon_{s}, & \mathbf{x}\in \Omega_{s};
        \end{cases} \\
        \bar{\kappa}^{2}(\mathbf{x}) &= 
        \begin{cases} 
             \epsilon_{m}\kappa_{m}^{2}, & \mathbf{x}\in\Omega_{m};  \\ 
             \epsilon_{i}(\mathbf{x})\kappa_{i}^{2}(\mathbf{x}), & \mathbf{x}\in\Omega_{i};  \\  
             \epsilon_{s}\kappa_{s}^{2}, & \mathbf{x}\in\Omega_{s}.
        \end{cases}
    \end{aligned}
\end{equation*}
While the model allows any continuous function of the intermediate parameters, we use linearly varying values for the solute and solvent properties. Precisely,
\begin{align*}
    \epsilon_i(\mathbf{x}) &= \epsilon_m + (\epsilon_s -\epsilon_m )\xi(\mathbf{x}), \\ 
    \kappa_{i}^{2}(\mathbf{x}) &= \epsilon_m\kappa^{2}_m  + (\epsilon_s\kappa^{2}_s -\epsilon_m\kappa^{2}_m)\xi(\mathbf{x}), \\
    \bar{\kappa}_{i}^{2}(\mathbf{x}) &= \frac{\epsilon_m\kappa^{2}_m + (\epsilon_s\kappa^{2}_s -\epsilon_m\kappa^{2}_m)\xi(\mathbf{x})}{\epsilon_m + (\epsilon_s -\epsilon_m )\xi(\mathbf{x})},
\end{align*} 
which yield globally continuous $\epsilon(\mathbf{x})$ and $\bar{\kappa}(\mathbf{x})$. Here, $\xi(\mathbf{x})$ is a geometric parameter that measures the relative position of the voxel center with respect to the two surface meshes. Its definition depends on the geometry of the problem and, in the general case, is computed as:
\begin{equation}
    \xi(\mathbf{x}) = \begin{cases}
        1, & \mathbf{x} \in \Gamma_s; \\
        -\frac{(\mathbf{x}_{\Gamma_m}(\mathbf{x})-\mathbf{x})\cdot (\mathbf{x}_{\Gamma_s}(\mathbf{x})-\mathbf{x}_{\Gamma_m}(\mathbf{x}))}{\left \| \mathbf{x}_{\Gamma_s}(\mathbf{x})-\mathbf{x}_{\Gamma_m}(\mathbf{x}) \right \|^{2}} & \mathbf{x} \in \Omega_i; \\
        0, & \mathbf{x} \in \Gamma_m;
    \end{cases}
\end{equation}
where $\mathbf{x}_{\Gamma_m}(\mathbf{x})$ and $\mathbf{x}_{\Gamma_s}(\mathbf{x})$ denote the centroids of the surface elements on $\Gamma_m$ and $\Gamma_s$, respectively, that are closest to the voxel centered at $\mathbf{x}$. To improve robustness and reduce inconsistencies arising from the mesh discretization, three independent values of $\xi(\mathbf{x})$ are computed using the three closest surface-element centroids on both $\Gamma_m$ and $\Gamma_s$. The final value of $\xi(\mathbf{x})$ is then taken as the average of these three estimates \cite{guerrero2025some}.

\end{document}